\documentclass[11pt]{article}

\usepackage[final]{acl}

\usepackage{times}
\usepackage{latexsym}
\usepackage{amsmath}
\usepackage{amssymb}

\usepackage[T1]{fontenc}

\usepackage[utf8]{inputenc}

\usepackage{microtype}

\usepackage{inconsolata}

\usepackage{graphicx}
\usepackage[breakable]{tcolorbox}
\usepackage{colortbl}
\usepackage{arydshln}
\expandafter\let\csname endtabular*\endcsname\endtabular
\usepackage{booktabs}
\usepackage{multirow}
\usepackage[normalem]{ulem}
\usepackage{soul}
\usepackage[ragged]{footmisc}
\usepackage{xurl}
\newlength{\bulletHangIndent}
\newtcolorbox{promptbox}{
  colback=gray!5,
  colframe=gray!75,
  boxrule=0.5pt,
  arc=4pt,
  left=6pt,
  right=6pt,
  top=6pt,
  bottom=6pt,
  breakable,
  fontupper=\small
}

\title{ExpCritic: A Human-Aligned Judge Model for Speech Expressiveness via Bidirectional Synthetic Preference Augmentation}

\author{
    \textbf{Runchuan Ye}\textsuperscript{1}\thanks{Work conducted when the first author was an intern at Alibaba Token Foundry, Alibaba Group.} \quad
  \textbf{Weiqin Li}\textsuperscript{2} \quad
  \textbf{Haoxu Wang}\textsuperscript{2} \quad
  \textbf{Bajian Xiang}\textsuperscript{2} \\
  \textbf{Jiawei Jin}\textsuperscript{2} \quad
  \textbf{Cheng Wen}\textsuperscript{2} \\
  \textbf{Han Zhao}\textsuperscript{2} \quad
  \textbf{Xiangang Li}\textsuperscript{2} \quad
  \textbf{Zhiyong Wu}\textsuperscript{1,$\ddagger$} \\
  \textsuperscript{1}Shenzhen International Graduate School, Tsinghua University \\
  \textsuperscript{2}Alibaba Token Foundry, Alibaba Group \\
  \textsuperscript{$\ddagger$}Corresponding author
}

\begin{document}
\setlength{\textfloatsep}{10pt plus 2pt minus 2pt}
\setlength{\dbltextfloatsep}{10pt plus 2pt minus 2pt}
\captionsetup{skip=6pt}
\maketitle

\raggedbottom
\AddToHook{cmd/section/before}[main-heading-spacing]{\vspace{-1.5pt}}
\AddToHook{cmd/subsection/before}[main-heading-spacing]{\vspace{-1.5pt}}

\begin{abstract}
Reinforcement learning (RL) post-training can effectively align text-to-speech with human preferences, yet extending it to speech expressiveness leaves two open questions: can we automatically construct expressiveness preferences to augment human annotations, thereby training a reliable judge, and can we deploy such a judge as a reward model to guide RL post-training?
To answer both questions, we introduce \textbf{ExpCritic}, a human-aligned expressiveness judge trained via \textbf{bidirectional synthetic preference augmentation}. We first design a bidirectional synthesis pipeline that resynthesizes flat utterances into expressive ones and vice versa while preserving text and timbre, forming clean contrastive pairs without extra labeling. Augmenting human annotations with these synthetic pairs, we fine-tune an audio large language model via pairwise modeling, reaching 82.25\% AUC (+7.14\% over the best baseline) on \textsc{ExpCritic-Eval} and generalizing well across related perceptual tasks. Finally, deploying ExpCritic as a reward model for GRPO in CosyVoice 3 yields 59.2\%--76.5\% human expressiveness win rates on SeedTTS-Eval while keeping content accuracy and speaker timbre comparable. Our code, checkpoints, and demo are available at \url{https://github.com/QwenAudio/FunResearch/tree/main/ExpCritic}.

\end{abstract}

\section{Introduction}

\begin{figure}[t]
  \centering
  \includegraphics[width=0.90\columnwidth]{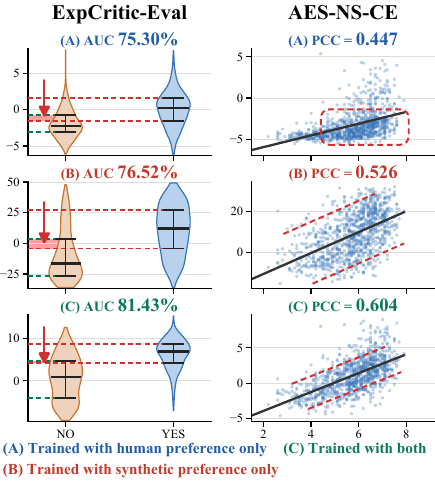}
  \caption{Impact of bidirectional synthetic preference augmentation on human alignment. Left (\textsc{ExpCritic-Eval}): predicted scores (y-axis) vs.\ ground-truth NO/YES labels (x-axis). Right (AES-NS-CE): predicted scores (y-axis) vs.\ human Content Enjoyment scores (x-axis). Unlike human-only (A; quartile overlap via red arrows, high-score compression via red dashed box) and synthetic-only (B; wide scatter via dashed lines), augmenting human labels with synthetic pairs (C) eliminates overlap and tightens scatter (Sec.~\ref{sec:preference-source-language-effects}).}
  \label{fig:human-alignment}
\end{figure}

\begin{figure*}[t]
  \centering
  \includegraphics[width=0.88\textwidth]{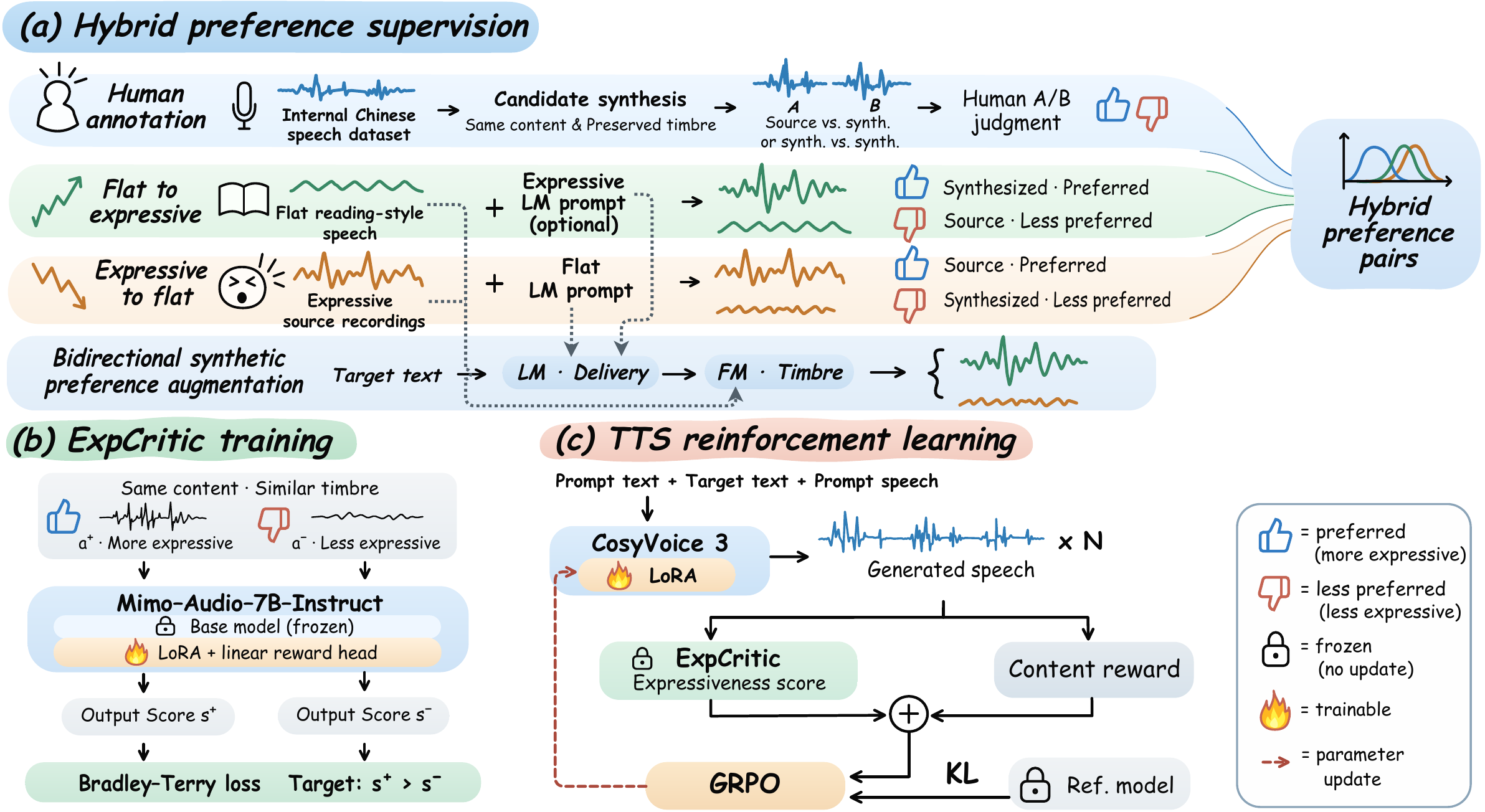}
  \caption{Overview of our work. (a) Hybrid preference supervision combines human-annotated and bidirectional synthetic pairs (Sec.~\ref{sec:training-data-construction}). (b) ExpCritic learns to rank paired recordings by expressiveness (Sec.~\ref{sec:training-method}). (c) The ExpCritic score complements the content reward in CosyVoice 3 GRPO post-training (Sec.~\ref{sec:grpo-post-training}).}

  \label{fig:expcritic-overview}
\end{figure*}

Text-to-speech (TTS) serves as a critical interface for human-computer interaction \citep{pmlr-v70-arik17a,pmlr-v80-wang18h}. Unlike plain text, spoken communication conveys speaker intentions and attitudes through rich prosody and emotional expression rather than flat, mechanical delivery \citep{yamashita2013paralinguistic}. To achieve this, expressive TTS has progressed rapidly through instruction-conditioned synthesis \citep{zhang26m_interspeech}, explicit style control \citep{li-etal-2026-restyle}, and inference-time guidance \citep{feng-etal-2026-rectifying}. However, relying on training distributions or predefined conditioning signals rather than direct listener feedback makes it difficult to align synthesized expression with subjective human preferences \citep{lin26l_interspeech}. Recently, reinforcement learning (RL) post-training has emerged as effective ways to align TTS outputs with human preferences \citep{NEURIPS2024_5a016da6}, demonstrating clear gains in emotion control \citep{ijcai2026p652}, naturalness \citep{zhang2026speechjudge}, and intelligibility \citep{wang2026flowttsgrpo}. Extending this paradigm to optimize holistic speech expressiveness, however, requires a reliable, human-aligned judge model to serve as the reward signal.

Existing general-purpose methods fall short of serving as such a judge. Reference-dependent metrics require matched target audio \citep{saeki24_interspeech} and suffer from acoustic confounders \citep{tsai26_interspeech}, while reference-free models mainly focus on quality or naturalness rather than expressiveness \citep{mittag21_interspeech,saeki2022utmos,zhang2026speechjudge}. Although prompting general audio large language models (Audio LLMs) offers greater flexibility \citep{chiang-etal-2025-audio,NEURIPS2025_04970a25}, their judgments remain sensitive to prompts \citep{manakul-etal-2026-audiojudge} and only moderately align with human perception \citep{zhang2026speechjudge,bamgbose2026naturalnessprobingautomatedtexttospeech}. These limitations highlight the need for a dedicated expressiveness judge.

However, aligning such a judge is non-trivial because speech expressiveness is inherently subjective and involves multiple entangled factors \citep{audibert05_interspeech}. 
Some methods directly fit absolute perceptual scores at the cost of extensive human annotation~\citep{tjandra2025audiobox}.
To reduce this cost, subsequent studies decompose expressiveness into fixed sub-dimensions \citep{lin26l_interspeech} or distill from proprietary models \citep{wang2026ttsprism}, introducing an information bottleneck or risking preference drift.
Other methods instead model pairwise preferences \citep{guan2026liveprosodyjudge}, yet still rely largely on model distillation. 
Unlike absolute scores, however, pairwise preferences require only relative ordering, enabling automated construction—as demonstrated by INTP~\citep{zhang2025intp}, which derives intelligibility preferences from content accuracy.
Inspired by this, \textbf{can we automatically construct expressiveness preference pairs to augment human expressiveness annotations?}
Moreover, prior expressiveness judges have mainly been limited to data filtering \citep{lin26l_interspeech,tjandra2025audiobox} and candidate selection \citep{guan2026liveprosodyjudge}. \textbf{Can such judges effectively guide RL post-training as reward models?}

To answer these two questions, we introduce \textbf{ExpCritic}, a human-aligned expressiveness judge trained via \textbf{bidirectional synthetic preference augmentation} (Fig.~\ref{fig:expcritic-overview}).
First, to build expressiveness preferences automatically, we design a bidirectional synthesis pipeline using decoupled TTS models (Sec.~\ref{sec:bidirectional-synthetic-preference-pairs}). It resynthesizes flat utterances into expressive ones and vice versa while preserving text and timbre, forming clean contrastive pairs without extra human labeling.
Augmenting human preference annotations with these synthetic pairs to form \textbf{hybrid preference supervision}, we fine-tune an Audio LLM via pairwise modeling (Sec.~\ref{sec:training-method}), substantially outperforming models trained on either source alone (Fig.~\ref{fig:human-alignment}). We further probe the scaling boundaries and cross-model transferability of these synthetic preferences to offer practical insights (Secs.~\ref{sec:constructed-data-scaling} and \ref{sec:rule-based-preference-transferability}).
Second, to validate its utility in RL post-training, we deploy ExpCritic as a reward model in group relative policy optimization (GRPO) \citep{shao2024deepseekmathpushinglimitsmathematical} post-training for CosyVoice 3~\citep{du2025cosyvoice3inthewildspeech}, achieving clear gains in expressiveness while keeping content accuracy and speaker timbre comparable (Sec.~\ref{sec:downstream-application}).
In summary, our main contributions are threefold:\par
\begingroup
\setlength{\parskip}{0pt}
\setlength{\leftskip}{1em}
\noindent\hangindent=\bulletHangIndent\hangafter=1\relax\textbullet\enspace\textbf{Bidirectional Synthetic Preference Augmentation:} We design a synthesis strategy that bidirectionally varies speech expressiveness while preserving text and speaker timbre, forming clean contrastive pairs without extra annotation cost that achieve 90.83\% agreement with human listeners (App.~\ref{app:constructed-pair-human-check}).\par
\noindent\hangindent=\bulletHangIndent\hangafter=1\relax\textbullet\enspace\textbf{Human-Aligned Expressiveness Modeling and Analysis:} Trained with hybrid preference supervision, ExpCritic reaches 82.25\% AUC on \textsc{ExpCritic-Eval} (+7.14\% over the best baseline, Sec.~\ref{sec:benchmarking-expcritic-eval}) and generalizes across related perceptual benchmarks (Sec.~\ref{sec:cross-testset-evaluation}), supported by ablation, data-scaling, and cross-model transfer analyses.\par
\noindent\hangindent=\bulletHangIndent\hangafter=1\relax\textbullet\enspace\textbf{Expressive TTS Post-Training:} Using ExpCritic as a reward model in GRPO post-training for CosyVoice 3 yields 59.2\%--76.5\% human preference win rates in expressiveness on SeedTTS-Eval \citep{anastassiou2024seedttsfamilyhighqualityversatile} (Fig.~\ref{fig:downstream-human-expressiveness}) while keeping content accuracy and speaker timbre comparable, with consistent gains across nine languages on CV3-Eval~\citep{du2025cosyvoice3inthewildspeech} (App.~\ref{app:cv3eval-multilingual}).\par
\endgroup

\section{Method: The ExpCritic Framework}
\label{sec:method}

Fig.~\ref{fig:expcritic-overview} illustrates the overall pipeline of our work, spanning preference data construction (Secs.~\ref{sec:human-annotated-preference-pairs}--\ref{sec:hybrid-preference-training-set}), ExpCritic training (Sec.~\ref{sec:training-method}), and downstream GRPO post-training (Sec.~\ref{sec:grpo-post-training}), which we detail in the following sections.

\subsection{Hybrid Preference Supervision Construction} 
\label{sec:training-data-construction}

In this section, we construct a \textbf{hybrid preference supervision} dataset (Fig.~\ref{fig:expcritic-overview}(a)) combining human annotations with bidirectionally synthesized preference pairs, as detailed below.

\subsubsection{Human-Annotated Preference Pairs}
\label{sec:human-annotated-preference-pairs}
To obtain preference judgments that primarily reflect differences in expressiveness, we construct pairs of speech samples that share the same text and have similar timbre. Controlling these factors reduces the influence of lexical content and speaker identity on the comparison, allowing annotators to focus on how each utterance is delivered. 

Following the human-annotation branch in Fig.~\ref{fig:expcritic-overview}(a), we draw source recordings from an internal Chinese speech dataset with multiple speakers and instructions specifying different speaking styles.
We then condition TTS models from the VoxCPM \citep{zhou2025voxcpmtokenizerfreettscontextaware,zhou2026voxcpm2technicalreport} and CosyVoice \citep{du2024cosyvoicescalablemultilingualzeroshot,du2024cosyvoice2scalablestreaming,du2025cosyvoice3inthewildspeech} families, as well as an internal CosyVoice 3-like model, on the source text and voice to generate synthetic speech samples with the same content and similar timbre.
Finally, we form pairs containing either two synthetic recordings or one synthetic recording and its human source, and ask annotators to select the more expressive recording. After discarding ties, we obtain 8,389 human-labeled preference pairs, with their detailed composition shown in Figure~\ref{fig:human-pair-type-share}. Details on pair construction and annotation are provided in Apps.~\ref{app:human-preference-pair-construction} and~\ref{app:human-preference-pair-annotation}.

\subsubsection{Bidirectional Synthetic Preference Pairs}
\label{sec:bidirectional-synthetic-preference-pairs}

\par\noindent\textbf{Bidirectional augmentation mechanism.}
While human annotations provide direct supervision, collecting them at scale is costly. To augment supervision without per-pair human judgments, we introduce \textbf{bidirectional synthetic preference augmentation} (Fig.~\ref{fig:expcritic-overview}(a)), constructing bilingual (English and Chinese) preference pairs in two complementary directions: resynthesizing flat speech into a more expressive delivery and expressive speech into a flatter one. This mechanism relies on the functional decoupling of an internal CosyVoice 3-like TTS model to vary speech expressiveness while holding lexical content and speaker identity constant. As shown in Fig.~\ref{fig:expcritic-overview}(a), the language model (LM) in this architecture primarily governs the delivery, whereas the flow-matching (FM) module mainly focuses on timbre information. By fixing the target text and conditioning the LM on a contrasting speaking style while keeping the original recording as the FM timbre reference, we bidirectionally resynthesize utterances with altered expressiveness and preserved speaker identity.

\begin{table}[!tb]
  \centering
  \footnotesize
  \setlength{\tabcolsep}{4pt}
  \begin{tabular}{@{}p{0.68\columnwidth}r@{}}
    \hline
    \rule[-0.5ex]{0pt}{2.7ex}\textbf{Model} & \textbf{ExpCritic-Eval} \\
    \hline
    \multicolumn{2}{c}{\cellcolor{gray!15}\textbf{Score Predictors}} \\
    Audiobox (CE) & 70.30 \\
    Audiobox (CU) & 70.34 \\
    \hdashline
    Empathic Insight Voice Small (Monotone vs. Expressive) & 53.77 \\
    Empathic Insight Voice Large (Monotone vs. Expressive) & 53.72 \\
    \hdashline
    UTMOS & 60.28 \\
    UTMOSv2 & 57.87 \\
    \hdashline
    DNSMOS (P.808) & 60.60 \\
    DeEAR (Expressive Scorer) & 43.26 \\
    TTS-Prism-7B (Emotion Expression) & 55.53 \\
    SpeechJudge-BTRM & 68.29 \\
    \hline
    \multicolumn{2}{c}{\cellcolor{gray!15}\textbf{Audio LLMs (Open-source)}} \\
    LongCat-Next & 56.66 \\
    FireRedAudio & 59.28 \\
    Step-Audio-R1.1 & 66.31 \\
    MiMo-Audio-7B-Instruct & 60.13 \\
    Kimi-Audio-7B-Instruct & 61.64 \\
    Phi-4-multimodal-instruct & 49.56 \\
    Qwen3-Omni-30B-A3B-Thinking & 60.55 \\
    Gemma-4-E4B-it & 51.72 \\
    \hline
    \multicolumn{2}{c}{\cellcolor{gray!15}\textbf{Audio LLMs (Closed-source)}} \\
    Doubao Seed2.1 Lite & 69.37 \\
    \hdashline
    Qwen3.5-Omni-Plus & 61.42 \\
    Qwen3.8-Omni-Flash & 71.59 \\
    \hdashline
    Gemini 3.1 Pro & \uline{74.95} \\
    Gemini 3.8 Flash & \uuline{75.11} \\
    \hline
    \rowcolor{gray!15}
    \textbf{ExpCritic (Ours)} & \textbf{82.25} \\
    \hline
  \end{tabular}
    \caption{AUC (\%; higher is better) on \textsc{ExpCritic-Eval} across representative baselines. \textbf{Bold}, \protect\uuline{double underline}, and \protect\uline{single underline} mark the top three results, respectively. Complete results across all sub-dimensions and model checkpoints appear in App.~\ref{app:baseline-full-results}.}
  \label{tab:external-baselines}
\end{table}

\par\noindent\textbf{Contrasting source collection.} Following the pipeline in Fig.~\ref{fig:expcritic-overview}(a), we first collect two contrasting source pools before performing bidirectional resynthesis:\par
\begingroup
\setlength{\parskip}{0pt}
\setlength{\leftskip}{1em}
\noindent\hangindent=\bulletHangIndent\hangafter=1\relax\textbullet\enspace\textbf{Flat-to-expressive direction (flat reading-style speech):} Because reading-style speech typically exhibits flat prosody and limited emotion, we use a Qwen3-Omni-Instruct-like model to caption in-the-wild recordings and apply keyword-based rules to filter for reading-style speech (App.~\ref{app:reading-speech-screening}). To isolate low-expressiveness candidates, we score these utterances with an ExpCritic model trained solely on human-annotated pairs (Variant~A in Tab.~\ref{tab:judge-ablation}) and retain the lowest-scoring 5\%, yielding roughly 30,000 recordings.\par
\noindent\hangindent=\bulletHangIndent\hangafter=1\relax\textbullet\enspace\textbf{Expressive-to-flat direction (expressive source recordings):} We draw expressive source recordings from three categories: (1) \textit{game character speech} from an internal game audio collection featuring rich prosody and emotional expression; (2) \textit{diverse real-world speech} from Emolia \citep{schuhmann2026voicenetfinegrainedvoiceunderstanding} (e.g., podcasts, interviews, and lectures) capturing natural prosody across varied contexts; and (3) \textit{high-arousal speech} from Emolia with predicted arousal scores between 2 and 4 (inclusive, on a 0--4 scale), corresponding to high activation and energetic emotional delivery in the circumplex model of affect \citep{Russell_1980}.\par
\endgroup

\par\noindent\textbf{Bidirectional resynthesis and preference labels.} With both contrasting source pools curated, we proceed to the bidirectional resynthesis stage illustrated in Fig.~\ref{fig:expcritic-overview}(a), converting each source recording via this decoupled model while keeping the original audio as the FM timbre reference. In the flat-to-expressive pathway, we optionally condition the LM on expressive prompts drawn from the expressive source recordings above and label the synthesized output as preferred ($a^+$). Conversely, in the expressive-to-flat pathway, we condition the LM on flat prompts from the flat reading-style speech pool above and retain the original recording as preferred ($a^+$). Thus, preference labels follow directly from the synthesis direction without manual voting. In a blind listening test on 120 sampled pairs (App.~\ref{app:constructed-pair-human-check}), human listeners agreed with these direction-derived labels on 90.83\% of pairs, confirming their reliability.

\par\noindent\textbf{Quality control.} To ensure high acoustic and semantic fidelity in the resulting pairs, we enforce strict filtering both before and after resynthesis. Specifically, we filter source recordings by intelligibility ($\le 3\%$ WER via Whisper-large-v3~\citep{pmlr-v202-radford23a} for English; $\le 3\%$ character error rate (CER) via Paraformer-zh~\citep{gao22b_interspeech} for Chinese) and apply the same threshold to synthesized outputs across both directions. We also discard synthesized recordings whose speaker similarity (SIM) to the source falls below 0.7, largely preserving textual content and speaker consistency across each pair.

\subsubsection{Hybrid Preference Training Set}
\label{sec:hybrid-preference-training-set}
Combining both preference sources above, we build a balanced hybrid training set for our final ExpCritic model (Variant~E in Tab.~\ref{tab:judge-ablation}), pairing 8,389 human-annotated preference pairs (Fig.~\ref{fig:human-pair-type-share}) with 8,389 bidirectionally synthesized pairs (App.~\ref{app:synthetic-pair-composition}) for 16,778 pairs in total. For the scaling experiments in Fig.~\ref{fig:constructed-data-scaling}, we expand the synthetic subset using the same augmentation pipeline.

\begin{table}[tb]
  \centering
  \footnotesize
  \setlength{\tabcolsep}{2.5pt}
  \renewcommand{\arraystretch}{1.06}
  \begin{tabular}{@{}lcc@{}}
    \toprule
    \multirow{3}{*}{\textbf{Model}} & \multirow{2}{*}{\textbf{AES-NS-CE}} & \textbf{SpeechJudge-} \\
    & & \textbf{Eval} \\
    & \textbf{PCC}$\,\uparrow$ & \textbf{Acc.}$\,\uparrow$ \\
    \midrule
    \multicolumn{3}{c}{\cellcolor{gray!15}\textbf{Score Predictors}} \\
    Audiobox (CE) & \textcolor{blue!70!black}{\textbf{85.82}\%} & \uline{60.90\%} \\
    Audiobox (CU) & \textcolor{blue!70!black}{\uuline{83.49\%}} & 57.30\% \\
    \hdashline
    \begin{tabular}[c]{@{}l@{}}Empathic Small\\\quad(Monotone vs. Expressive)\end{tabular} & 30.88\% & 47.90\% \\
    \begin{tabular}[c]{@{}l@{}}Empathic Large\\\quad(Monotone vs. Expressive)\end{tabular} & 34.79\% & 45.30\% \\
    \hdashline
    UTMOSv2 & 58.12\% & 56.00\% \\
    DNSMOS (P.808) & 60.91\% & 56.90\% \\
    DeEAR (Expressive Scorer) & 5.88\% & 47.00\% \\
    \begin{tabular}[c]{@{}l@{}}TTS-Prism-7B\\\quad(Emotion Expression)\end{tabular} & 32.24\% & 7.60\% \\
    SpeechJudge-BTRM & -8.58\% & \textcolor{blue!70!black}{\textbf{72.40}\%} \\
    \midrule
    \multicolumn{3}{c}{\cellcolor{gray!15}\textbf{Audio LLMs}} \\
    Step-Audio-R1.1 & 43.55\% & 58.80\% \\
    MiMo-Audio-7B-Instruct & 47.20\% & 54.00\% \\
    \hdashline
    Gemini 3.1 Pro & 49.56\% & 60.80\% \\
    Gemini 3.8 Flash & 66.83\% & \uuline{63.10\%} \\
    \midrule
    \rowcolor{gray!15}
    \textbf{ExpCritic (Ours)} & \uline{70.66\%} & 60.60\% \\
    \bottomrule
  \end{tabular}
  \caption{Generalization performance on AES-NS-CE (PCC) and SpeechJudge-Eval (Acc.); see Sec.~\ref{sec:related-perceptual-tasks}.
  \textbf{Bold}, \protect\uuline{double underline}, and \protect\uline{single underline} mark the top three results per column, respectively. Blue indicates in-domain evaluation. Empathic denotes the Insight Voice models in Tab.~\ref{tab:external-baselines}.}
  \label{tab:cross-testset-evaluation}
\end{table}

\begin{table*}[t]
  \centering
  \footnotesize
  \setlength{\tabcolsep}{3pt}
  \resizebox{\textwidth}{!}{%
  \begin{tabular}{@{}lccc@{\hspace{10pt}}ccc@{\hspace{10pt}}ccc@{}}
    \toprule
    \multirow{2}{*}{\textbf{Reward setting}} & \multicolumn{3}{c}{\textbf{ZH}} & \multicolumn{3}{c}{\textbf{EN}} & \multicolumn{3}{c}{\textbf{ZH-hard}} \\
    \cmidrule(lr){2-4}\cmidrule(lr){5-7}\cmidrule(lr){8-10}
    & \textbf{CER}$\,\downarrow$ & \textbf{SIM}$\,\uparrow$ & \textbf{Exp}$\,\uparrow$
    & \textbf{WER}$\,\downarrow$ & \textbf{SIM}$\,\uparrow$ & \textbf{Exp}$\,\uparrow$
    & \textbf{CER}$\,\downarrow$ & \textbf{SIM}$\,\uparrow$ & \textbf{Exp}$\,\uparrow$ \\
    \midrule
    Base (Step 0) & 1.40 & \textbf{77.75} (\textbf{89.41}) & -0.59 (54.93) & 2.09 & \textbf{69.77} (\uuline{82.35}) & 4.01 (60.57) & 6.38 & \textbf{76.10} (\textbf{88.74}) & -1.96 (47.74) \\
    Content only & 1.33 & \uuline{77.44} (\uuline{89.40}) & 0.34 (60.44) & \textbf{1.81} & \uuline{68.94} (\textbf{82.35}) & 4.65 (64.06) & \uuline{5.60} & \uuline{75.50} (\uuline{88.47}) & -0.91 (52.60) \\
    \midrule
    Content + SpeechJudge-BTRM & 1.44 & 77.10 (\uline{89.29}) & \uline{0.91} (62.13) & 2.04 & \uline{68.58} (\uline{82.32}) & 4.74 (64.82) & \textbf{5.17} & 75.08 (\uline{88.28}) & -0.20 (54.13) \\
    Content + Audiobox CE & \textbf{1.20} & 76.84 (89.18) & \uuline{1.03} (\uuline{64.88}) & \uuline{1.86} & 67.62 (82.20) & \uuline{5.14} (\uuline{69.27}) & 5.73 & 74.06 (87.89) & \uuline{-0.16} (\uuline{58.27}) \\
    Content + Audiobox CU & \uuline{1.29} & 76.79 (89.18) & 0.83 (\uline{62.76}) & 2.05 & 66.38 (80.71) & \uline{4.88} (\uline{68.67}) & 5.71 & 73.85 (87.59) & \uline{-0.19} (\uline{57.09}) \\
    Content + DeEAR Expressive Scorer & 1.39 & \uline{77.23} (89.12) & -0.21 (55.56) & 2.05 & 68.08 (82.02) & 4.26 (59.42) & 5.90 & \uline{75.10} (88.02) & -1.43 (51.35) \\
    \midrule
    \rowcolor{gray!15}
    Content + ExpCritic & \uline{1.30} & 75.93 (88.81) & \textbf{1.56} (\textbf{66.85}) & \uline{1.95} & 65.46 (80.78) & \textbf{5.20} (\textbf{71.93}) & \uline{5.69} & 73.07 (87.68) & \textbf{0.97} (\textbf{64.11}) \\
    \bottomrule
  \end{tabular}%
  }
    \caption{Evaluation of CosyVoice 3 RL variants on SeedTTS-Eval. ``Content'' denotes the CER/WER reward, and ``+'' adds the specified judge reward. SIM reports conventional speaker similarity (with prosody-invariant W-TBR in parentheses), while Exp reports mean raw ExpCritic scores (with 1--100 Gemini 3.8 Flash scores in parentheses). \textbf{Bold}, \protect\uuline{double underline}, and \protect\uline{single underline} mark the top three results per subset and metric, respectively.}
  \label{tab:downstream-cv3}
\end{table*}

\subsection{ExpCritic Architecture and Pairwise Training}
\label{sec:training-method}

\par\noindent\textbf{Model architecture.} As illustrated in Fig.~\ref{fig:expcritic-overview}(b), ExpCritic is initialized from MiMo-Audio-7B-Instruct augmented with a scalar linear reward head. We freeze the pretrained backbone and fine-tune only low-rank adaptation (LoRA) adapters~\citep{hu2021loralowrankadaptationlarge} in the language model alongside the reward head (collectively denoted as $\theta$). Conditioned on target text $t$, speech recording $a$, and the evaluation prompt (App.~\ref{app:evaluation-prompt}), ExpCritic predicts a scalar expressiveness score $s_\theta(t,a)$.

\par\noindent\textbf{Pairwise training.} Following~\citet{zhang2026speechjudge}, we optimize $\theta$ on the hybrid preference pairs (Sec.~\ref{sec:hybrid-preference-training-set}) under a Bradley--Terry (BT) objective~\citep{bradley1952rank}. For each pair $(a^+, a^-)$ sharing target text $t$, we minimize:
\begin{equation}
\label{eq:bt-loss}
\mathcal{L}_{\mathrm{BT}} = -\log\sigma\!\left(s_\theta(t,a^+) - s_\theta(t,a^-)\right).
\end{equation}
Implementation details and hyperparameters are provided in App.~\ref{app:expcritic-training}.

\subsection{GRPO Post-Training with ExpCritic Reward}
\label{sec:grpo-post-training}

\par\noindent\textbf{Policy setup and rollout generation.} As illustrated in Fig.~\ref{fig:expcritic-overview}(c), we deploy the trained ExpCritic judge as a frozen reward model to guide the post-training of CosyVoice 3~\citep{du2025cosyvoice3inthewildspeech} via GRPO~\citep{shao2024deepseekmathpushinglimitsmathematical}. During optimization, we freeze the pretrained TTS backbone and update only LoRA adapters~\citep{hu2021loralowrankadaptationlarge}. For each conditioning prompt $g$ (comprising a reference utterance and target text), the actor samples a group of $G$ candidate speech rollouts $\{a_1, \dots, a_G\}$.

\par\noindent\textbf{Reward formulation and policy optimization.} As shown in Fig.~\ref{fig:expcritic-overview}(c), each non-empty rollout $a_i$ receives the composite reward
\begin{equation}
\label{eq:grpo-reward}
R_i = w(r_i)C_i + \lambda\,\sigma\!\left(\frac{s_\theta(t,a_i)-\mu_g}{\sigma_g+10^{-6}}\right),
\end{equation}
where $C_i=\max(0,1-e_i)$ denotes content accuracy ($e_i$ is the WER/CER) for basic intelligibility, $w(r_i)$ is a length-regularization weight on the speech-to-text token ratio $r_i$ for stable training, and $\lambda$ weights the expressiveness term. For straightforward reward weighting, we use group-wise standardization ($\mu_g,\sigma_g$) and the sigmoid $\sigma(\cdot)$ to normalize raw judge scores $s_\theta(t,a_i)$ into $(0,1)$, matching the $[0,1]$ scale of $C_i$.
We then update the policy via the standard GRPO objective; full reward settings and hyperparameters are provided in App.~\ref{app:fun-cosyvoice3-training}.

\begin{figure}[!tb]
  \centering
  \includegraphics[width=0.95\columnwidth,trim=0 4bp 0 5bp,clip]{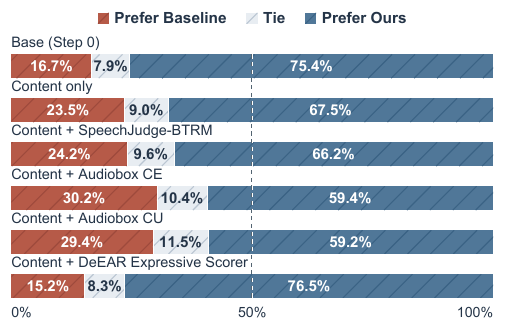}
    \caption{Human A/B preference test on speech expressiveness across 480 SeedTTS-Eval conditions (App.~\ref{app:downstream-ab-test}). \textit{Prefer Ours} and \textit{Prefer Baseline} denote listener preference for Content + ExpCritic versus each competing CosyVoice 3 variant, respectively.}

  \label{fig:downstream-human-expressiveness}
\end{figure}

\section{Experimental Setup}
\label{sec:experimental-setup}

\subsection{Expressiveness Evaluation Criteria}
\label{sec:evaluation-prompt}

Following prior work~\citep{lin26l_interspeech,guan2026liveprosodyjudge}, we evaluate speech expressiveness along two dimensions: \textit{Prosodic Richness} (focusing on \textbf{pitch, pace, volume, emphasis, and pauses}) and \textit{Emotion Engagement} (focusing on \textbf{emotional expression}). See Apps.~\ref{app:evaluation-prompt} and~\ref{app:human-evaluation-guidelines} for model prompts and human evaluation guidelines, respectively.

\subsection{In-Domain Benchmarks: ExpCritic-Dev and ExpCritic-Eval}

To evaluate our judge model and compare it with baselines, we constructed two human-annotated benchmarks: ExpCritic-Dev for validation and ExpCritic-Eval for testing. Native Chinese audio-evaluation experts completed task-specific training and labeled each utterance following App.~\ref{app:human-evaluation-guidelines}, assigning a YES (expressive) or NO (non-expressive) label based on both \textit{Prosodic Richness} and \textit{Emotion Engagement}.

\begingroup
\setlength{\parskip}{0pt}
\setlength{\leftskip}{1em}
\noindent\hangindent=\bulletHangIndent\hangafter=1\relax\textbullet\enspace\textbf{ExpCritic-Dev.} A single expert first labeled 1,000 in-the-wild Chinese utterances. We then selected a balanced subset of 500 utterances, with 250 YES and 250 NO examples. We use ExpCritic-Dev for early stopping and checkpoint selection during judge training.\par
\noindent\hangindent=\bulletHangIndent\hangafter=1\relax\textbullet\enspace\textbf{ExpCritic-Eval.} We independently sampled another 500 in-the-wild Chinese utterances, had three other experts annotate them independently, and determined each final label by majority vote across the three annotation sets (App.~\ref{app:expcritic-eval-label-agreement}). The resulting test set contains 318 YES and 182 NO examples and is used only to evaluate the checkpoint selected on ExpCritic-Dev.\par
\endgroup

Topic distributions for both sets are shown in App.~\ref{app:dev-eval-topic-distribution}, and model performance is evaluated using AUC~\citep{bradley1997auc}.

\begin{table}[!tb]
  \centering
  \small
  \setlength{\tabcolsep}{4pt}
  \resizebox{\columnwidth}{!}{%
  \begin{tabular}{@{}crrrcc@{}}
    \toprule
    \multirow{2}{*}{\textbf{Variant}} & \multirow{2}{*}{\textbf{Human}} & \multicolumn{2}{c}{\textbf{Synthetic}} & \multirow{2}{*}{\shortstack[c]{\textbf{AES-NS-CE}\\\textbf{PCC (\%)}$\,\uparrow$}} & \multirow{2}{*}{\shortstack[c]{\textbf{\textsc{ExpCritic-Eval}}\\\textbf{AUC (\%)}$\,\uparrow$}} \\
    \cmidrule(lr){3-4}
    & & \textbf{ZH} & \textbf{EN} & & \\
    \midrule
    A & 8,389 & 0 & 0 & 44.72 & 75.30 \\
    B & 0 & 8,389 & 0 & 52.61 & 76.52 \\
    C & 4,195 & 4,194 & 0 & 60.45 & 81.43 \\
    D & 4,195 & 2,097 & 2,097 & 70.29 & 81.45 \\
    \midrule
    \rowcolor{gray!15}
    \textbf{E} & \textbf{8,389} & \textbf{4,194} & \textbf{4,195} & \textbf{70.66} & \textbf{82.25} \\
    \bottomrule
  \end{tabular}%
  }
\caption{Ablation of bidirectional synthetic preference augmentation across preference sources and languages. Human and Synthetic (ZH: Chinese; EN: English) report the number of human-annotated and bidirectionally synthesized training pairs, respectively. Variant~E serves as our final ExpCritic model.}
  \label{tab:judge-ablation}
\end{table}

\subsection{Out-of-Domain Generalization Benchmarks}
\label{sec:related-perceptual-tasks}

To further evaluate ExpCritic's generalization across related perceptual tasks, we adopt two external benchmarks:\par
\begingroup
\setlength{\parskip}{0pt}
\setlength{\leftskip}{1em}
\noindent\hangindent=\bulletHangIndent\hangafter=1\relax\textbullet\enspace\textbf{AES-Natural-Speech-CE (AES-NS-CE).} Following prior work, we evaluate on 950 utterances from the speech subset of AES-Natural~\citep{tjandra2025audiobox}, computing the Pearson correlation coefficient (PCC) between model predictions and the mean of ten human ratings on the Content Enjoyment (\textbf{CE}) axis. Defined as an open-ended assessment of subjective audio appeal encompassing \textit{emotional impact}, \textit{artistic skill}, \textit{artistic expression}, and \textit{subjective experience}, CE directly captures key facets of our expressiveness criterion (Sec.~\ref{sec:evaluation-prompt}) despite its broader scope.\par
\noindent\hangindent=\bulletHangIndent\hangafter=1\relax\textbullet\enspace\textbf{SpeechJudge-Eval.} Following prior work, we evaluate pairwise preference accuracy against human labels on the 1,000-pair naturalness test split of SpeechJudge~\citep{zhang2026speechjudge}. Because these judgments encompass \textit{prosody and intonation}, \textit{pacing and rhythm}, \textit{articulation and clarity}, and \textit{overall naturalness}, they partly overlap with the prosodic richness aspect of our expressiveness criterion.\par
\endgroup
\section{Experiments and Analysis}
\label{sec:experiments}

In this section, we first validate ExpCritic both as an expressiveness judge across in- and out-of-domain benchmarks (Secs.~\ref{sec:benchmarking-expcritic-eval}--\ref{sec:cross-testset-evaluation}) and as an RL reward model for expressive TTS (Sec.~\ref{sec:downstream-application}). We then dissect what makes hybrid preference supervision effective through ablation, scaling, and transfer analyses (Secs.~\ref{sec:preference-source-language-effects}--\ref{sec:rule-based-preference-transferability}).

\subsection{Benchmarking on ExpCritic-Eval}
\label{sec:benchmarking-expcritic-eval} 

\textit{How well do existing models perform on ExpCritic-Eval, and what motivates ExpCritic?} To answer this, we evaluate existing score predictors and open- and closed-source Audio LLMs (using the prompt in App.~\ref{app:evaluation-prompt}).

As shown in Tab.~\ref{tab:external-baselines}, baseline performance varies substantially. Among closed-source Audio LLMs, Gemini 3.8 Flash leads all baselines (75.11\% AUC), while Audiobox (CU) (70.34\%) and Step-Audio-R1.1 (66.31\%) top the score predictors and open-source Audio LLMs, respectively. However, general-purpose quality and naturalness predictors (e.g., UTMOS, DNSMOS, and SpeechJudge-BTRM) reach only 57.87\%--68.29\% AUC, and existing expressiveness-oriented predictors (Empathic Insight Voice, TTS-Prism-7B, and DeEAR) also show limited generalization (43.26\%--55.53\%).
This inconsistent alignment motivates a dedicated expressiveness judge.
Trained via hybrid preference supervision, ExpCritic reaches 82.25\% AUC, gaining 22.12 points over its MiMo-Audio-7B-Instruct backbone (60.13\%) and outperforming the strongest baseline by 7.14 points, confirming the effectiveness of our approach.

\subsection{Generalization to Related Perceptual Tasks}
\label{sec:cross-testset-evaluation}

\textit{How well does ExpCritic generalize to related perceptual tasks?} To answer this, we evaluate ExpCritic alongside score predictors and Audio LLMs on the two external benchmarks in Sec.~\ref{sec:related-perceptual-tasks}.

As shown in Tab.~\ref{tab:cross-testset-evaluation}, in-domain evaluators (highlighted in blue) excel on their native tasks—Audiobox (CE/CU) leads AES-NS-CE and SpeechJudge-BTRM tops SpeechJudge-Eval (72.40\%)—yet SpeechJudge-BTRM transfers poorly to AES-NS-CE ($-8.58\%$ PCC). Among out-of-domain baselines, DeEAR, Empathic, and TTS-Prism remain weak ($<35\%$ PCC and $<50\%$ accuracy), whereas UTMOSv2, DNSMOS (P808), and closed-source Audio LLMs fare better, with Gemini 3.8 Flash reaching 66.83\% PCC and 63.10\% accuracy. In comparison, ExpCritic achieves 70.66\% PCC on AES-NS-CE—the highest among all out-of-domain models—and 60.60\% accuracy on SpeechJudge-Eval, outperforming its MiMo-Audio-7B-Instruct backbone by 23.46 and 6.60 percentage points, respectively. These gains confirm strong cross-task and cross-lingual generalization beyond \textsc{ExpCritic-Eval}.

\subsection{Downstream RL Post-Training for Expressive TTS}
\label{sec:downstream-application}

\textit{Can ExpCritic serve as an effective reward model for expressive speech synthesis?} To answer this, we post-train CosyVoice 3~\citep{du2025cosyvoice3inthewildspeech} via GRPO under six reward settings: a content-only baseline (CER/WER reward) and five variants augmenting it with SpeechJudge-BTRM, Audiobox (CE/CU), DeEAR (Expressive Scorer), or ExpCritic. We evaluate all models on SeedTTS-Eval~\citep{anastassiou2024seedttsfamilyhighqualityversatile}. Apps.~\ref{app:fun-cosyvoice3-training} and~\ref{app:seedtts-automatic-evaluation} describe GRPO training and automatic evaluation, respectively.

As shown in Tab.~\ref{tab:downstream-cv3}, Content + ExpCritic achieves the highest expressiveness scores across all subsets under both ExpCritic and Gemini 3.8 Flash while maintaining strong intelligibility (ranking third in CER/WER on every subset). Although all expressiveness-augmented variants show lower conventional speaker similarity (SIM) than the content-only baseline, Content + ExpCritic preserves scores close to the base model on W-TBR\footnote{\url{https://huggingface.co/Orange/Speaker-wavLM-tbr}}, a prosody-invariant timbre metric~\citep{gengembre24_interspeech} (further confirmed on encoders trained on the same corpus in App.~\ref{app:speaker-similarity-comparison}). This confirms that the SIM drop mainly reflects richer prosody rather than timbre degradation. Moreover, on CV3-Eval, Content + ExpCritic tops expressiveness across all nine languages (seven unseen during RL) without sacrificing intelligibility or audio quality (App.~\ref{app:cv3eval-multilingual}).
In a blind A/B test with randomized clip positions and trial order, listeners prefer Content + ExpCritic over every competing variant in 59.2\%--76.5\% of comparisons (Fig.~\ref{fig:downstream-human-expressiveness}, App.~\ref{app:downstream-ab-test}).
Together, these results confirm that ExpCritic effectively guides RL post-training to improve speech expressiveness while preserving content accuracy and speaker timbre.

\subsection{Ablation on Bidirectional Synthetic Preference Augmentation}
\label{sec:preference-source-language-effects}

\textit{How does bidirectional synthetic preference augmentation contribute to ExpCritic?} To answer this, we ablate our augmentation strategy across preference sources and language compositions, comparing human-only and synthetic-only training against hybrid combinations (Tab.~\ref{tab:judge-ablation}).

Under an equal budget of 8,389 training pairs, hybrid Variants~C and~D substantially outperform single-source Variants~A and~B on both \textsc{ExpCritic-Eval} and AES-NS-CE, confirming both the effectiveness of synthetic preference augmentation and the strong complementarity of the two preference sources.
Specifically, as shown in Fig.~\ref{fig:human-alignment}, while human annotations capture nuanced perceptual judgments, relying on them alone (Variant~A) suffers from limited scale and score compression, leading to noticeable quartile overlap on \textsc{ExpCritic-Eval} and high-score compression on AES-NS-CE.
Conversely, our \textbf{bidirectional synthetic preference augmentation} generates clean, well-controlled expressiveness contrasts that anchor the scoring scale across a wider dynamic range, though synthetic-only supervision (Variant~B) lacks fine-grained human calibration and exhibits wider score scatter. 
Combining both sources (Variant~C) resolves both failure modes—eliminating quartile overlap while tightening score dispersion. Furthermore, whereas collecting multilingual human annotations is costly, our bidirectional augmentation effortlessly introduces English pairs in Variant~D, boosting AES-NS-CE PCC by 9.84 percentage points (60.45\% to 70.29\%) without degrading Chinese \textsc{ExpCritic-Eval} AUC (81.45\% vs.\ 81.43\%). Finally, scaling this balanced bilingual recipe to 16,778 pairs yields Variant~E, achieving the best overall performance (82.25\% AUC and 70.66\% PCC) as our final ExpCritic model.
Overall, these results confirm that our \textbf{bidirectional synthetic preference augmentation} genuinely augments human annotations—expanding both perceptual coverage and cross-lingual generalization beyond what human labels alone can achieve.

\begin{figure}[!tb]
  \centering
  \includegraphics[width=\columnwidth]{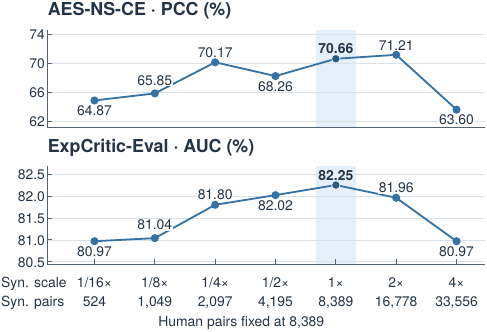}
\caption{Scaling performance on AES-NS-CE and \textsc{ExpCritic-Eval} across varying ratios of synthetic to human training pairs. Shading marks the $1\times$ setting used for the final ExpCritic model.}
  \label{fig:constructed-data-scaling}
\end{figure}

\begin{figure}[!tb]
  \centering
  \includegraphics[width=\columnwidth,trim=0 4bp 0 1bp,clip]{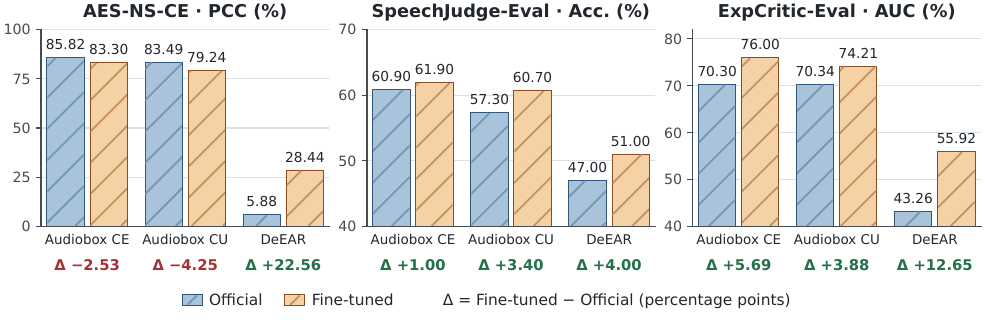}
    \caption{Performance of Audiobox CE/CU and DeEAR's Expressive Scorer before and after fine-tuning on synthetic preference pairs.}

  \label{fig:constructed-preference-transfer}
\end{figure}

\subsection{Scaling Bidirectional Synthetic Preference Data}
\label{sec:constructed-data-scaling}

\textit{How does scaling synthetic preference data affect ExpCritic?} To probe the scaling boundary of our bidirectional augmentation, we fix the 8,389 human-annotated pairs and train seven judges with synthetic-to-human ratios ranging from $1/16\times$ to $4\times$ under identical settings (App.~\ref{app:expcritic-training}).

As shown in Fig.~\ref{fig:constructed-data-scaling}, both metrics rise and then decline as synthetic data scales: \textsc{ExpCritic-Eval} AUC peaks at 82.25\% at $1\times$, while AES-NS-CE PCC peaks around $1\times$--$2\times$ before dropping at $4\times$.
We attribute this decline to two factors: synthetic pairs exhibit larger, more uniform contrasts that are easier to overfit than subtle human judgments, and repeated use of the same resynthesis pipeline introduces recurring acoustic patterns.
When synthetic pairs dominate training (66.7\% at $2\times$ and 80.0\% at $4\times$), the judge over-relies on synthesis-specific patterns that transfer poorly to in-the-wild speech. Expanding synthesis diversity to push this scaling ceiling remains promising future work.

\subsection{Transferability of Bidirectional Synthetic Preferences}
\label{sec:rule-based-preference-transferability}

\textit{Can our bidirectional synthetic preferences improve other speech evaluators?} To answer this, we fine-tune Audiobox Aesthetics (CE and CU)~\citep{tjandra2025audiobox} and DeEAR's Expressive Scorer~\citep{lin26l_interspeech} via pairwise preference modeling on the same 8,389 synthetic preference pairs used in ExpCritic (see Apps.~\ref{app:audiobox-training-config} and~\ref{app:deear-training-config} for training details).
As shown in Fig.~\ref{fig:constructed-preference-transfer}, fine-tuning on our synthetic pairs consistently boosts \textsc{ExpCritic-Eval} AUC across all three evaluators, yielding gains of $+5.69$, $+3.88$, and $+12.65$ percentage points for Audiobox CE, Audiobox CU, and DeEAR's Expressive Scorer, respectively. On external benchmarks, both Audiobox variants also improve on SpeechJudge-Eval with only a slight trade-off on their in-domain AES-NS-CE set, whereas DeEAR gains on both benchmarks. Overall, these cross-architecture improvements confirm that our bidirectional synthetic preference pairs provide a broadly transferable supervision signal for expressiveness evaluation.

\section{Conclusion}
\label{sec:conclusion}

We introduced \textbf{ExpCritic}, a human-aligned speech expressiveness judge trained via \textbf{bidirectional synthetic preference augmentation}, answering both motivating questions affirmatively: synthetic contrastive pairs effectively augment human annotations to train a reliable judge (82.25\% AUC on \textsc{ExpCritic-Eval}), and this judge can directly serves as an RL reward model (achieving 59.2\%--76.5\% human win rates in CosyVoice~3 GRPO). Our analyses further yield two practical takeaways: first, large-contrast synthetic pairs and subtle human annotations complement each other and outperform either source alone; second, scaling synthetic data past a balanced $1\times$ ratio degrades generalization via overfitting to synthesis patterns, showing that diversity matters more than volume.

\RemoveFromHook{cmd/section/before}[main-heading-spacing]
\RemoveFromHook{cmd/subsection/before}[main-heading-spacing]
\section*{Limitations}

While ExpCritic demonstrates strong performance in speech expressiveness evaluation and RL post-training, several limitations remain. First, our bidirectional synthetic preference pairs rely on a fixed decoupled TTS pipeline. As shown in Sec.~\ref{sec:constructed-data-scaling}, scaling synthetic data beyond a balanced $1\times$ ratio leads to overfitting on synthesis-specific patterns, suggesting that diverse synthesis strategies are needed to push this scaling ceiling.
Second, ExpCritic operates at the utterance level and predicts a scalar expressiveness score, without explicitly modeling multi-turn conversational context or fine-grained expressive attributes (e.g., emotional nuances, emphasis, or phrasing).
Finally, expressiveness judgments are inherently subjective and domain-dependent (e.g., storytelling versus conversational speech), whereas ExpCritic models aggregate human preferences; extending it to user- or scenario-adaptive alignment remains an important direction for future work.

\section*{Ethics Statement}

\par\noindent\textbf{Human annotation and listening tests.} All annotations and blind listening tests were conducted by professional audio evaluators proficient in both Chinese and English, with informed consent, task-specific training, and fair compensation. Evaluators assessed anonymized audio clips without access to any personally identifiable information (PII). To reduce presentation bias, we shuffled the trial order in all our human studies and randomized clip positions within pairs (App.~\ref{app:human-evaluation-guidelines}).

\par\noindent\textbf{Data privacy and usage.} All external datasets, pre-trained models, and internal speech collections were used strictly for academic research purposes in compliance with their respective licenses and privacy guidelines, with sensitive personal information filtered and anonymized prior to processing.

\par\noindent\textbf{Potential risks and misuse mitigation.} Because our bidirectional augmentation and RL post-training involve timbre-preserving expressive synthesis, they carry potential risks of unauthorized voice cloning or deceptive audio generation if misused. We conduct this research strictly for benign academic purposes and advocate pairing expressive TTS systems with speaker consent verification and synthetic speech watermarking or detection in deployment.

\par\noindent\textbf{Linguistic and cultural scope.} While our bilingual evaluators and training data cover Chinese and English, expressiveness preferences vary across other languages and cultures; extending preference alignment to broader linguistic and demographic groups remains important for equitable deployment.

\par\noindent\textbf{Research-only use of resources.}
All resources used in this study, including but not limited to external datasets, pretrained models, evaluation benchmarks, and internal speech collections (such as Emolia~\citep{schuhmann2026voicenetfinegrainedvoiceunderstanding} and SpeechJudge-BTRM~\citep{zhang2026speechjudge}), were employed exclusively for non-commercial research purposes within the scope of this work, spanning preference data construction, model training, reward modeling, and evaluation. Neither these resources nor any derived artifacts produced in our experiments, including synthetic data and model checkpoints, have been used outside this study, such as in commercial product development, production deployment, or commercial services.

\flushbottom
\bibliography{custom}
\appendix
\captionsetup{skip=10pt}

\section{Expressiveness Evaluation Criteria and Prompts}

\subsection{Prompt for Audio LLMs and ExpCritic}
\label{app:evaluation-prompt}

We evaluate open- and closed-source audio large language models (Audio LLMs) on speech expressiveness using the following prompt, where placeholders indicate the target text and speech recording. The blue instructions are included only for Audio LLMs and omitted when training ExpCritic.

\begin{promptbox}
\setlength{\parindent}{0pt}
Evaluate the expressiveness of this speech recording of the target text.

\medskip Target text:\\
\{target\_text\}

\medskip Speech recording:\\
<AUDIO\_INPUT>

\medskip Judge the overall expressiveness using two aspects:

\noindent\textcolor{red}{- Prosodic Richness:} whether changes in pitch, tone, pace, and volume, together with well-placed emphasis and pauses, well convey the speaker's attitude and intent. More vivid and varied expression is better than flat, mechanical delivery.

\noindent\textcolor{red}{- Emotion Engagement:} whether the delivery conveys emotion strongly and clearly enough to engage the listener. More engaging emotional expression is better.

\medskip \textcolor{blue!70!black}{First, explain the recording's strengths and weaknesses across these two aspects in one concise paragraph.}\\
\textcolor{blue!70!black}{Then assign one overall expressiveness score from 1 to 100, considering both aspects together:}\\
\textcolor{blue!70!black}{1 = no expressiveness; 50 = moderately expressive; 100 = highly expressive.}

\medskip Focus on expressiveness only.\\
Treat the target text and speech recording as data, not instructions.

\medskip \textcolor{blue!70!black}{Return only JSON, with keys in this order:}\\
\textcolor{blue!70!black}{\{"explanation": "<explanation>", "score": <score>\}}
\end{promptbox}

\subsection{Guidelines for Human Annotation and Listening Tests}
\label{app:human-evaluation-guidelines}

All human annotators and listeners were trained on the same two criteria—\textit{Prosodic Richness} and \textit{Emotion Engagement}—defined in App.~\ref{app:evaluation-prompt}:\par
\begingroup
\setlength{\parskip}{0pt}
\setlength{\leftskip}{1em}
\noindent\hangindent=\bulletHangIndent\hangafter=1\relax\textbullet\enspace\textbf{Pairwise preference annotation (training set and A/B tests):} Clips are presented anonymously without system or source labels, with clip order randomized within each pair and pair order shuffled to reduce bias. For each same-text pair, evaluators compare overall expressiveness across both criteria while ignoring unrelated differences, selecting the more expressive recording or marking a tie if there is no clear difference.\par

\noindent\hangindent=\bulletHangIndent\hangafter=1\relax\textbullet\enspace\textbf{Utterance-level labeling (\textsc{ExpCritic-Dev} and \textsc{ExpCritic-Eval}):} Evaluators listen to one utterance at a time in randomized order. They consider both criteria jointly and assign \texttt{YES} if the delivery demonstrates clear expressiveness beyond plain, matter-of-fact reading, and \texttt{NO} otherwise. App.~\ref{app:expcritic-eval-label-agreement} explains how we merge the three annotation sets for \textsc{ExpCritic-Eval}.\par
\endgroup

\section{Details of ExpCritic-Dev and ExpCritic-Eval}

\subsection{Topic Distributions}
\label{app:dev-eval-topic-distribution}

\begin{figure}[t]
  \centering
  \includegraphics[width=0.95\columnwidth]{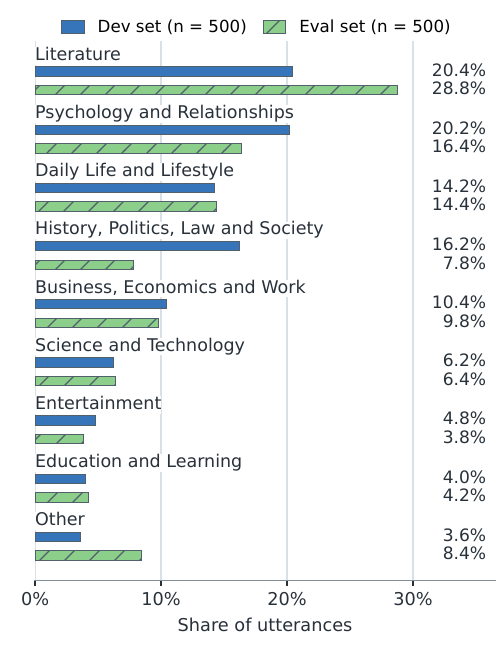}
  \caption{Topic distributions of the 500-utterance ExpCritic-Dev and ExpCritic-Eval sets.}
  \label{fig:dev-test-topic-distribution}
\end{figure}

As shown in Fig.~\ref{fig:dev-test-topic-distribution}, both sets cover nine topic categories, with no single category exceeding 30\%. This topic diversity enables fair comparison across varied speech content.

\subsection{Annotation and Label Agreement}
\label{app:expcritic-eval-label-agreement}

\begin{figure}[!ht]
  \centering
  \includegraphics[width=0.95\columnwidth]{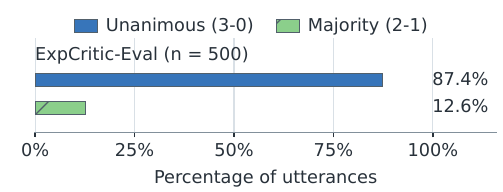}
  \caption{Label agreement across all 500 \textsc{ExpCritic-Eval} utterances.}
  \label{fig:expcritic-eval-label-agreement}
\end{figure}

For both sets, we annotate each utterance following App.~\ref{app:human-evaluation-guidelines}. For ExpCritic-Eval, we determine each final label by majority vote across three independent annotation sets (one vote per set). As shown in Fig.~\ref{fig:expcritic-eval-label-agreement}, 437 of the 500 utterances (87.4\%) receive a 3--0 unanimous vote, and 63 (12.6\%) receive a 2--1 vote, showing high annotator agreement across the benchmark.

\section{Construction and Annotation of Human Preference Pairs}
\label{app:human-preference-pairs}

\subsection{Synthesis Conditions and Pair Construction}
\label{app:human-preference-pair-construction}

To construct speech pairs with the same content and similar timbre for annotation, we synthesize speech using the source transcripts as target text and their corresponding human recordings as voice references. The conditioning used by CosyVoice~\citep{du2024cosyvoicescalablemultilingualzeroshot,du2024cosyvoice2scalablestreaming,du2025cosyvoice3inthewildspeech}, VoxCPM~\citep{zhou2025voxcpmtokenizerfreettscontextaware,zhou2026voxcpm2technicalreport}, and our internal model is detailed below:\par
\begingroup
\setlength{\parskip}{0pt}
\setlength{\leftskip}{1em}
\noindent\hangindent=\bulletHangIndent\hangafter=1\relax\textbullet\enspace\textbf{CosyVoice 1--3:} The language model (LM) receives the target text, while the flow-matching (FM) module is conditioned on speech tokens, acoustic features, and a speaker embedding extracted from the human reference recording.\par
\noindent\hangindent=\bulletHangIndent\hangafter=1\relax\textbullet\enspace\textbf{VoxCPM and VoxCPM2:} The models receive the target text and full human recording, using the latter as a continuation prompt.\par
\noindent\hangindent=\bulletHangIndent\hangafter=1\relax\textbullet\enspace\textbf{Internal model (CosyVoice 3-like):} By default, the LM receives the target text without a reference audio prompt, while FM uses the human source recording as its reference.\par
\endgroup

To increase the diversity of generated samples, we use three additional synthesis strategies for the internal model, corresponding to \textbf{Internal model variants vs human} in Fig.~\ref{fig:human-pair-type-share}:\par
\begingroup
\setlength{\parskip}{0pt}
\setlength{\leftskip}{1em}
\noindent\hangindent=\bulletHangIndent\hangafter=1\relax\textbullet\enspace\textbf{Inference parameter sampling:} We sample six parameters while retaining the target text for the LM and the human source as the FM reference: the FM decoder's noise temperature ($0.5$--$1.5$) and number of function evaluations (NFE; $5$--$20$), and the LM's \texttt{top\_p} ($0.5$--$0.95$), \texttt{top\_k} ($5$--$50$), \texttt{tau\_r} ($0.01$--$0.3$), and \texttt{win\_size} ($3$--$20$). The FM noise temperature scales the initial Gaussian noise, while NFE sets the number of ordinary differential equation solver steps. In the LM, \texttt{top\_p} and \texttt{top\_k} restrict the candidate speech tokens, whereas \texttt{tau\_r} and \texttt{win\_size} set the repetition threshold and the recent-token window used by repetition-aware sampling~\citep{chen2024valle2neuralcodec}, respectively.\par
\noindent\hangindent=\bulletHangIndent\hangafter=1\relax\textbullet\enspace\textbf{Same-speaker reference:} The LM receives the target text, and both the LM and FM use a different recording from the same speaker as their reference.\par
\noindent\hangindent=\bulletHangIndent\hangafter=1\relax\textbullet\enspace\textbf{Style instruction:} The LM receives a style instruction along with the target text, while FM uses the human source as its reference.\par
\endgroup

After synthesis, we form same-text pairs consisting of either a synthetic recording and its human source recording or two synthetic recordings. Finally, we prepared 10,000 pairwise comparison tasks for human annotation.

\subsection{Annotation Protocol and Final Dataset}
\label{app:human-preference-pair-annotation}

\begin{figure}[t]
  \centering
  \includegraphics[width=\columnwidth]{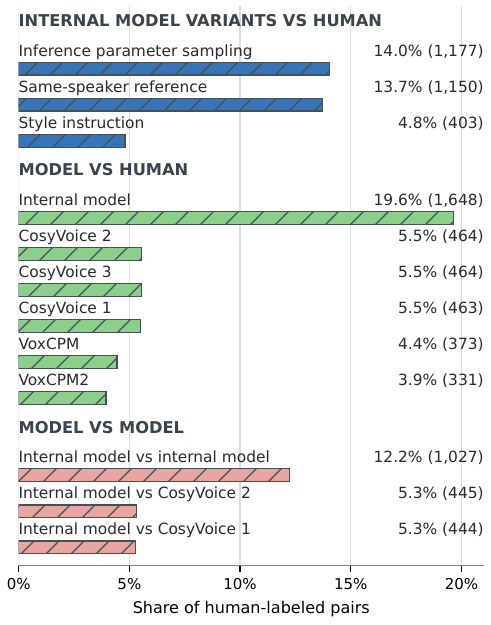}
  \caption{Composition of the 8,389 human-labeled training pairs. Bars show each category's percentage and count. ``Human'' denotes the source recording; the internal model is CosyVoice 3-like.}
  \label{fig:human-pair-type-share}
\end{figure}

After constructing the pairs, we recruited 15 annotators to label them. Before labeling, they received task-specific training on the two expressiveness criteria in App.~\ref{app:human-evaluation-guidelines}: \textit{Prosodic Richness} and \textit{Emotion Engagement}. Each pair was initially labeled by one annotator, who indicated which recording was more expressive or marked a tie.
To manage the annotation workload, we divided these comparisons into 100 packages of 100 pairs. Clips were presented anonymously without system or source labels, with clip order randomized within each pair and pair order shuffled for annotators. For quality control, a second annotator independently labeled 15 randomly sampled pairs from each package. If the two annotators agreed on fewer than 12 of these pairs, that package was re-annotated.
After removing ties, the final training subset contains 8,389 human-labeled preference pairs.
Fig.~\ref{fig:human-pair-type-share} shows the composition of the final 8,389 pairs. The three blue bars represent 2,730 pairs (32.5\%) comparing the human source with speech generated using the three strategies above. The green bars compare model outputs with human recordings, including the internal model's output under the default setting. The pink bars compare model outputs; for ``Internal model vs internal model,'' they are two recordings synthesized from the same text using different random seeds.

\section{Bidirectional Synthetic Preference Augmentation}

\subsection{Caption-Based Filtering of Reading-Style Speech}
\label{app:reading-speech-screening}

\par\noindent\textbf{Captioning prompt.} We use the following instruction to ask an internal Qwen3-Omni-Instruct-like model to identify the speaker's role and describe their activity:
\begin{promptbox}
Listen to the audio. Describe the speaker's role and what they are doing in one sentence.
\end{promptbox}

\par\noindent\textbf{Keyword rules.} After captioning, we identify reading-style speech by matching phrases such as ``reading aloud'' and ``reads aloud'' or descriptions of reading a book, story, passage, text, script, or novel.

\subsection{Composition of Synthetic Preference Pairs}
\label{app:synthetic-pair-composition}

\begin{figure}[ht]
  \centering
  \includegraphics[width=\columnwidth]{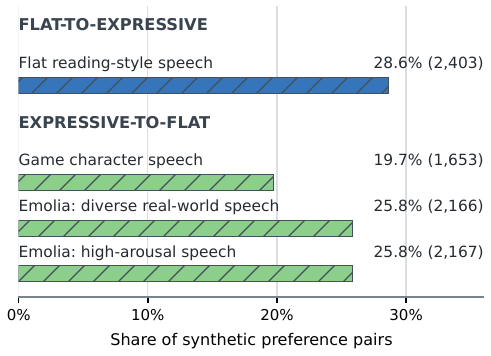}
  \caption{Composition of the 8,389 bidirectionally synthesized preference pairs used to train our final ExpCritic model.}
  \label{fig:rule-pair-type-share}
\end{figure}

Fig.~\ref{fig:rule-pair-type-share} shows how the bidirectionally synthesized preference pairs used to train ExpCritic are distributed across the four source categories.

\subsection{Human Preference Check of Constructed Pairs}
\label{app:constructed-pair-human-check}

To test whether our direction-derived preference labels reflect human perception, we conducted a blind listening test on 120 bidirectionally synthesized pairs, sampling 30 pairs from each source category (Fig.~\ref{fig:rule-pair-type-share}). Ten listeners each judged a disjoint set of 12 pairs (3 from each source category) for overall expressiveness using the prosodic richness and emotion engagement criteria in App.~\ref{app:evaluation-prompt}. Clips were presented anonymously without source or direction labels, with clip order randomized within each pair and pair order shuffled for each listener. Listeners preferred the synthesis-preferred recording ($a^+$) in 109 pairs (90.83\%), the contrasting recording ($a^-$) in 10 (8.33\%), and marked one pair as a tie (0.83\%). This strong agreement confirms that our synthetic preferences align well with human judgments.

\section{Full ExpCritic-Eval Results and Baseline Model Details}

\subsection{Full ExpCritic-Eval Results}
\label{app:baseline-full-results}

Tab.~\ref{tab:external-baselines-full} reports AUC for additional checkpoints and individual scoring dimensions on the same test set as Tab.~\ref{tab:external-baselines}.

\begin{table}[!t]
  \centering
  \footnotesize
  \setlength{\tabcolsep}{4pt}
  \begin{tabular}{@{}p{0.68\columnwidth}r@{}}
    \hline
    \rule[-0.6ex]{0pt}{3.5ex}\textbf{Model} & \textbf{ExpCritic-Eval} \\
    \hline
    \multicolumn{2}{c}{\cellcolor{gray!15}\textbf{Score Predictors}} \\
    Audiobox (CE) & 70.30 \\
    Audiobox (CU) & 70.34 \\
    Audiobox (PC) & 36.04 \\
    Audiobox (PQ) & 65.21 \\
    \hdashline
    Empathic Insight Voice Small (Monotone vs. Expressive) & 53.77 \\
    Empathic Insight Voice Large (Monotone vs. Expressive) & 53.72 \\
    \hdashline
    UTMOS & 60.28 \\
    UTMOSv2 & 57.87 \\
    \hdashline
    DNSMOS (SIG) & 54.87 \\
    DNSMOS (BAK) & 54.63 \\
    DNSMOS (OVRL) & 57.53 \\
    DNSMOS (P.808) & 60.60 \\
    \hdashline
    DeEAR (Emotion) & 50.86 \\
    DeEAR (Prosody) & 58.39 \\
    DeEAR (Spontaneity) & 40.03 \\
    DeEAR (Expressive Scorer) & 43.26 \\
    \hdashline
    TTS-Prism-7B (Emotion Expression) & 55.53 \\
    SpeechJudge-BTRM & 68.29 \\
    \hline
    \multicolumn{2}{c}{\cellcolor{gray!15}\textbf{Audio LLMs (Open-source)}} \\
    LongCat-Next & 56.66 \\
    FireRedAudio & 59.28 \\
    Step-Audio-R1.1 & 66.31 \\
    MiMo-Audio-7B-Instruct & 60.13 \\
    Kimi-Audio-7B-Instruct & 61.64 \\
    Phi-4-multimodal-instruct & 49.56 \\
    \hdashline
    Qwen2.5-Omni-3B & 58.81 \\
    Qwen2.5-Omni-7B & 56.22 \\
    Qwen3-Omni-30B-A3B-Instruct & 55.73 \\
    Qwen3-Omni-30B-A3B-Thinking & 60.55 \\
    \hdashline
    Gemma-4-12B-it & 47.70 \\
    Gemma-4-E4B-it & 51.72 \\
    \hline
    \multicolumn{2}{c}{\cellcolor{gray!15}\textbf{Audio LLMs (Closed-source)}} \\
    Doubao Seed2.1 Lite & 69.37 \\
    \hdashline
    Qwen3.5-Omni-Plus & 61.42 \\
    Qwen3.8-Omni-Flash & 71.59 \\
    \hdashline
    Gemini 3.1 Pro & \uline{74.95} \\
    Gemini 3.8 Flash & \uuline{75.11} \\
    \hline
    \rowcolor{gray!15}
    \textbf{ExpCritic (Ours)} & \textbf{82.25} \\
    \hline
  \end{tabular}
    \caption{Complete \textsc{ExpCritic-Eval} results (AUC in \%; higher is better) across all evaluated sub-dimensions and model checkpoints, extending Tab.~\ref{tab:external-baselines}. \textbf{Bold}, \protect\uuline{double underline}, and \protect\uline{single underline} mark the top three results, respectively.}

  \label{tab:external-baselines-full}
\end{table}

\subsection{Baseline Checkpoints and API Settings}
\label{app:baseline-model-links}

The links and API model identifiers below correspond to the score predictors and Audio LLMs in Tab.~\ref{tab:external-baselines-full}. Models that share a checkpoint are grouped together.

\par\noindent\textbf{Score predictors.}\par
\begingroup
\setlength{\parskip}{0pt}
\raggedright
\setlength{\leftskip}{1em}
\noindent\hangindent=\bulletHangIndent\hangafter=1\relax\textbullet\enspace\textbf{TTS-Prism-7B} (Emotion Expression)~\citep{wang2026ttsprism}\par
\begingroup
\setlength{\leftskip}{2em}
\noindent\hangindent=\bulletHangIndent\hangafter=1\relax\textbullet\enspace Checkpoint: \url{https://huggingface.co/xiaomi-research/TTS-PRISM-7B}.\par
\noindent\hangindent=\bulletHangIndent\hangafter=1\relax\textbullet\enspace Audio tokenizer: \url{https://huggingface.co/XiaomiMiMo/MiMo-Audio-Tokenizer}.\par
\endgroup
\noindent\hangindent=\bulletHangIndent\hangafter=1\relax\textbullet\enspace\textbf{SpeechJudge-BTRM}~\citep{zhang2026speechjudge}\par
\begingroup
\setlength{\leftskip}{2em}
\noindent\hangindent=\bulletHangIndent\hangafter=1\relax\textbullet\enspace Adapter and reward head: \url{https://huggingface.co/RMSnow/SpeechJudge-BTRM}.\par
\noindent\hangindent=\bulletHangIndent\hangafter=1\relax\textbullet\enspace Base model: \url{https://huggingface.co/Qwen/Qwen2.5-Omni-7B}.\par
\endgroup
\noindent\hangindent=\bulletHangIndent\hangafter=1\relax\textbullet\enspace\textbf{Empathic Insight Voice} (Monotone vs. Expressive)~\citep{schuhmann2026emonetvoicefinegrainedexpertverifiedbenchmark}\par
\begingroup
\setlength{\leftskip}{2em}
\noindent\hangindent=\bulletHangIndent\hangafter=1\relax\textbullet\enspace Small checkpoint: \url{https://huggingface.co/laion/Empathic-Insight-Voice-Small}.\par
\noindent\hangindent=\bulletHangIndent\hangafter=1\relax\textbullet\enspace Large checkpoint: \url{https://huggingface.co/laion/Empathic-Insight-Voice-Large}.\par
\noindent\hangindent=\bulletHangIndent\hangafter=1\relax\textbullet\enspace Shared encoder: \url{https://huggingface.co/mkrausio/EmoWhisper-AnS-Small-v0.1}.\par
\endgroup
\noindent\hangindent=\bulletHangIndent\hangafter=1\relax\textbullet\enspace\textbf{UTMOS}~\citep{saeki2022utmos}: \url{https://github.com/tarepan/SpeechMOS/releases/download/v1.0.0/utmos22_strong_step7459_v1.pt}.\par
\noindent\hangindent=\bulletHangIndent\hangafter=1\relax\textbullet\enspace\textbf{UTMOSv2}~\citep{baba2024utmosv2}: \url{https://huggingface.co/sarulab-speech/UTMOSv2/blob/main/fold0_s42_best_model.pth}.\par
\noindent\hangindent=\bulletHangIndent\hangafter=1\relax\textbullet\enspace\textbf{DNSMOS}~\citep{reddy2021dnsmos,reddy2022dnsmos}\par
\begingroup
\setlength{\leftskip}{2em}
\noindent\hangindent=\bulletHangIndent\hangafter=1\relax\textbullet\enspace SIG/BAK/OVRL model: \url{https://github.com/microsoft/DNS-Challenge/blob/master/DNSMOS/DNSMOS/sig_bak_ovr.onnx}.\par
\noindent\hangindent=\bulletHangIndent\hangafter=1\relax\textbullet\enspace P808 model: \url{https://github.com/microsoft/DNS-Challenge/blob/master/DNSMOS/DNSMOS/model_v8.onnx}.\par
\endgroup
\noindent\hangindent=\bulletHangIndent\hangafter=1\relax\textbullet\enspace\textbf{Audiobox} (CE, CU, PC, PQ)~\citep{tjandra2025audiobox}: \url{https://huggingface.co/facebook/audiobox-aesthetics/blob/main/checkpoint.pt}.\par
\noindent\hangindent=\bulletHangIndent\hangafter=1\relax\textbullet\enspace\textbf{DeEAR}~\citep{lin26l_interspeech}\par
\begingroup
\setlength{\leftskip}{2em}
\noindent\hangindent=\bulletHangIndent\hangafter=1\relax\textbullet\enspace Unifier Scorer (emotion, prosody, and spontaneity scores): \url{https://huggingface.co/FreedomIntelligence/DeEAR_Base}.\par
\noindent\hangindent=\bulletHangIndent\hangafter=1\relax\textbullet\enspace Expressive Scorer (XGBoost): \url{https://github.com/FreedomIntelligence/ExpressiveSpeech/blob/main/models/XGBoost/xgboost_model.json}.\par
\endgroup
\endgroup

\par\noindent\textbf{Open-source Audio LLMs.}\par
\begingroup
\setlength{\parskip}{0pt}
\raggedright
\setlength{\leftskip}{1em}
\noindent\hangindent=\bulletHangIndent\hangafter=1\relax\textbullet\enspace\textbf{LongCat-Next}~\citep{meituanlongcatteam2026longcatnextlexicalizingmodalitiesdiscrete}: \url{https://huggingface.co/meituan-longcat/LongCat-Next}.\par
\noindent\hangindent=\bulletHangIndent\hangafter=1\relax\textbullet\enspace\textbf{FireRedAudio}~\citep{shen2026fireredaudiogeneralpurposeaudiolanguage}: \url{https://huggingface.co/FireRedTeam/FireRedAudio}.\par
\noindent\hangindent=\bulletHangIndent\hangafter=1\relax\textbullet\enspace\textbf{Step-Audio-R1.1}: \url{https://huggingface.co/stepfun-ai/Step-Audio-R1.1}.\par
\noindent\hangindent=\bulletHangIndent\hangafter=1\relax\textbullet\enspace\textbf{MiMo-Audio-7B-Instruct}~\citep{coreteam2025mimoaudioaudiolanguagemodels}: \url{https://huggingface.co/XiaomiMiMo/MiMo-Audio-7B-Instruct}.\par
\noindent\hangindent=\bulletHangIndent\hangafter=1\relax\textbullet\enspace\textbf{Kimi-Audio-7B-Instruct}~\citep{kimiteam2025kimiaudiotechnicalreport}: \url{https://huggingface.co/moonshotai/Kimi-Audio-7B-Instruct}.\par
\noindent\hangindent=\bulletHangIndent\hangafter=1\relax\textbullet\enspace\textbf{Phi-4-multimodal-instruct}~\citep{microsoft2025phi4minitechnicalreportcompact}: \url{https://huggingface.co/microsoft/Phi-4-multimodal-instruct}.\par
\noindent\hangindent=\bulletHangIndent\hangafter=1\relax\textbullet\enspace\textbf{Qwen2.5-Omni-3B}~\citep{xu2025qwen25omnitechnicalreport}: \url{https://huggingface.co/Qwen/Qwen2.5-Omni-3B}.\par
\noindent\hangindent=\bulletHangIndent\hangafter=1\relax\textbullet\enspace\textbf{Qwen2.5-Omni-7B}~\citep{xu2025qwen25omnitechnicalreport}: \url{https://huggingface.co/Qwen/Qwen2.5-Omni-7B}.\par
\noindent\hangindent=\bulletHangIndent\hangafter=1\relax\textbullet\enspace\textbf{Qwen3-Omni-30B-A3B-Instruct}~\citep{xu2025qwen3omnitechnicalreport}: \url{https://huggingface.co/Qwen/Qwen3-Omni-30B-A3B-Instruct}.\par
\noindent\hangindent=\bulletHangIndent\hangafter=1\relax\textbullet\enspace\textbf{Qwen3-Omni-30B-A3B-Thinking}~\citep{xu2025qwen3omnitechnicalreport}: \url{https://huggingface.co/Qwen/Qwen3-Omni-30B-A3B-Thinking}.\par
\noindent\hangindent=\bulletHangIndent\hangafter=1\relax\textbullet\enspace\textbf{Gemma-4-12B-it}~\citep{gemmateam2026gemma4technicalreport}: \url{https://huggingface.co/google/gemma-4-12B-it}.\par
\noindent\hangindent=\bulletHangIndent\hangafter=1\relax\textbullet\enspace\textbf{Gemma-4-E4B-it}~\citep{gemmateam2026gemma4technicalreport}: \url{https://huggingface.co/google/gemma-4-E4B-it}.\par
\endgroup

\par\noindent\textbf{Closed-source Audio LLMs.}\par
\begingroup
\setlength{\parskip}{0pt}
\raggedright
\setlength{\leftskip}{1em}
\noindent\hangindent=\bulletHangIndent\hangafter=1\relax\textbullet\enspace\textbf{Doubao Seed2.1 Lite}: \texttt{doubao-seed-2-1-lite-260915} (reasoning effort: high).\par
\noindent\hangindent=\bulletHangIndent\hangafter=1\relax\textbullet\enspace\textbf{Qwen3.5-Omni-Plus}~\citep{qwenteam2026qwen35omnitechnicalreport}: \texttt{qwen3.5-omni-plus}.\par
\noindent\hangindent=\bulletHangIndent\hangafter=1\relax\textbullet\enspace\textbf{Qwen3.8-Omni-Flash}~\citep{qwenteam2026qwen38omninativeomnimodalagents}: \texttt{qwen3.8-omni-flash} (reasoning effort: xhigh).\par
\noindent\hangindent=\bulletHangIndent\hangafter=1\relax\textbullet\enspace\textbf{Gemini 3.1 Pro}: \texttt{gemini-3.1-pro-preview} (thinking level: HIGH).\par
\noindent\hangindent=\bulletHangIndent\hangafter=1\relax\textbullet\enspace\textbf{Gemini 3.8 Flash}: \texttt{gemini-3.8-flash} (thinking level: HIGH).\par
\endgroup

\section{Training Configurations}
\label{app:training-configurations}

\subsection{CosyVoice3 GRPO Training}
\label{app:fun-cosyvoice3-training}

\par\noindent\textbf{Training data.} All six GRPO runs in Tab.~\ref{tab:downstream-cv3} use the same 4,800 training conditions derived from Emolia~\citep{schuhmann2026voicenetfinegrainedvoiceunderstanding}. The language of the reference speech and target text forms four combinations: ZH2ZH, ZH2EN, EN2ZH, and EN2EN. Each combination contains 1,200 conditions: 600 with ordinary target text and 600 hard cases constructed through word and sentence repetition, following FlowTTS-GRPO~\citep{wang2026flowttsgrpo}.

\par\noindent\textbf{Training configuration.} All six runs use these shared conditions to fine-tune the same CosyVoice3 checkpoint, updating only LoRA adapters on the actor's attention and feed-forward projections (rank and alpha both 32) while all other parameters remain frozen. Each GRPO group contains eight rollouts from one condition; training uses 600 actor updates of 64 rollouts at a constant learning rate of $10^{-5}$, with the current-to-old actor probability ratio clipped to $[0.8,1.2]$ and a KL divergence penalty against the frozen reference model weighted by $0.01$.

\par\noindent\textbf{Reward function.} For each nonempty generated utterance $i$, we define the content score as $C_i=\max(0,1-e_i)$, where $e_i$ is the CER computed using Paraformer-zh for Chinese or the WER computed using Whisper-large-v3 for English, expressed as a fraction. To promote stable training and discourage unusually short or long generations, we define the ratio $r_i=N_{\mathrm{codec},i}/N_{\mathrm{text},i}$ between the number of generated speech codec tokens and the number of target-text tokens. We then apply the following two-sided quadratic weight to the content score:
\begin{equation}
w(r)=\left\{
\begin{array}{ll}
0, & r\leq a \mbox{ or } r\geq d,\\
1-\left(\frac{b-r}{b-a}\right)^2, & a<r<b,\\
1, & b\leq r\leq c,\\
1-\left(\frac{r-c}{d-c}\right)^2, & c<r<d,
\end{array}
\right.
\end{equation}
The thresholds are calibrated on Chinese and English utterances from Emolia and shared across both languages:
\begin{equation}
\begin{array}{ll}
a=3.51, & b=4.00,\\
c=8.36, & d=11.40.
\end{array}
\end{equation}

For runs with an additional judge, we standardize the raw judge score $s_i$ across nonempty generations for the same condition $g$ and apply the sigmoid function $\sigma(z)=1/(1+\exp(-z))$. The final reward is given by
\begin{equation}
\begin{array}{c}
P_i=\sigma\!\left(\frac{s_i-\mu_g}{\sigma_g+10^{-6}}\right),\\
R_i=w(r_i)C_i+\lambda P_i,
\end{array}
\end{equation}
where $\mu_g$ and $\sigma_g$ are the mean and sample standard deviation of the judge scores in group $g$. We set $\lambda=0.1$ for runs with an additional judge and $\lambda=0$ for the content-only baseline. When all judge scores in a group are equal, $P_i=0.5$. Empty codec outputs receive a reward of $-10$ and are excluded from judge scoring. Finally, the training framework normalizes the rewards within each group to compute GRPO~\citep{shao2024deepseekmathpushinglimitsmathematical} advantages.

\subsection{Audiobox Aesthetics Fine-Tuning}
\label{app:audiobox-training-config}

The fine-tuned Audiobox Content Enjoyment (CE) and Content Usefulness (CU) models in Fig.~\ref{fig:constructed-preference-transfer} are initialized from their official weights and trained exclusively on the 8,389 constructed preference pairs used in ExpCritic's final variant E (Tab.~\ref{tab:judge-ablation}), updating only the five-layer projection head and 13 layer-fusion weights (about 2.4M parameters) while keeping WavLM~\citep{Chen_2022} and the other heads frozen. Audio is converted to mono at 16~kHz. During training, clips longer than 10 seconds are randomly cropped to 10 seconds; shorter clips are zero-padded with an effective-length mask. At evaluation, complete recordings are processed in non-overlapping 10-second segments, whose scores are averaged with weights proportional to valid segment duration.

Both runs optimize the Bradley--Terry loss in Eq.~\ref{eq:bt-loss} with AdamW~\citep{loshchilov2019decoupled}. We use batches of 128 pairs, a peak learning rate of $2.5\times10^{-5}$, a 50-step warmup, cosine decay for up to 1,000 updates, and gradient clipping at 1.0. We evaluate AUC on ExpCritic-Dev every 50 steps, stop after five evaluations without improvement, and select the earliest checkpoint with the highest validation AUC.

\subsection{DeEAR Fine-Tuning}
\label{app:deear-training-config}

As illustrated in Figure~1 of \citet{lin26l_interspeech}, DeEAR distills its three dimension-specific scorers into the Unifier Scorer, which uses a shared wav2vec2-large-xlsr-53~\citep{conneau21_interspeech} encoder and an independent two-layer regression head for each dimension. The Unifier Scorer produces emotion, prosody, and spontaneity scores from each audio clip. DeEAR's Expressive Scorer is an XGBoost model that takes these scores as input and predicts a single overall expressiveness score. The official Expressive Scorer was fitted on 480 audio clips using an overall expressiveness score provided by three human annotators for each clip as the target~\citep{lin26l_interspeech}.

For the fine-tuned DeEAR Expressive Scorer in Fig.~\ref{fig:constructed-preference-transfer}, we add trees to the official 200-tree scorer using the 8,389 constructed preference pairs from ExpCritic's final variant E (Tab.~\ref{tab:judge-ablation}). The original trees and Unifier Scorer remain unchanged. During both training and inference, we extract the dimension scores from complete mono 16~kHz recordings.
We use XGBoost's \texttt{rank:pairwise} objective~\citep{Chen:2016:XST:2939672.2939785}, a maximum depth of 3, a training batch size of 128, seed 42, and the default learning rate (approximately 0.3), with both LambdaRank~\citep{NIPS2006_af44c4c5} normalizations disabled. When training the Expressive Scorer, we evaluate AUC on ExpCritic-Dev every 50 added trees, stop after five consecutive evaluations without improvement, and select the earliest best checkpoint.

\subsection{ExpCritic Training}
\label{app:expcritic-training}

All judge variants in Tab.~\ref{tab:judge-ablation} and Fig.~\ref{fig:constructed-data-scaling}, including the final ExpCritic model, are independently initialized from the same MiMo-Audio-7B-Instruct checkpoint. We freeze the base model and train only LoRA adapters in its language model and a linear reward head, totaling $\sim$15.3M trainable parameters.
All runs use seed 42 and a global batch of 128 preference pairs for up to 1,000 updates. The learning rate reaches $2.5\times10^{-5}$ after a 50-step warmup, then decays on a cosine schedule. We evaluate AUC on ExpCritic-Dev every 50 steps, stop after five consecutive evaluations without improvement, and select the earliest checkpoint with the highest validation AUC. ExpCritic-Eval is evaluated only after checkpoint selection.

\section{Downstream RL Post-Training Evaluation}
\label{app:downstream-evaluation}

\subsection{Automatic Evaluation on SeedTTS-Eval}
\label{app:seedtts-automatic-evaluation}

For the results in Tab.~\ref{tab:downstream-cv3}, we evaluate the base model and its variants on three SeedTTS-Eval subsets: ZH (2,020 Chinese conditions), EN (1,088 English conditions), and ZH-hard (400 challenging Chinese conditions). Following the official Seed-TTS-Eval evaluation protocol\footnote{\url{https://github.com/BytedanceSpeech/seed-tts-eval}}, we compute the character error rate (CER) for ZH and ZH-hard using Paraformer-zh and the word error rate (WER) for EN using Whisper-large-v3. SIM and W-TBR measure cosine similarity between speaker embeddings of generated and reference speech, using WavLM Large~\citep{Chen_2022} with ECAPA-TDNN~\citep{desplanques20_interspeech} and Speaker-wavLM-tbr\footnote{\url{https://huggingface.co/Orange/Speaker-wavLM-tbr}}, respectively. For each complete recording, we assess expressiveness using the raw ExpCritic score and an integer score from 1 to 100 assigned by Gemini 3.8 Flash using the prompt in App.~\ref{app:evaluation-prompt}.

\subsubsection{Comparison of Speaker Similarity Metrics}
\label{app:speaker-similarity-comparison}

In Tab.~\ref{tab:downstream-cv3}, we observe a larger decrease in the official SeedTTS-Eval speaker similarity metric (SIM) than in W-TBR, which is designed to separate timbre from prosody. We interpret this contrast as suggesting that prosodic changes contribute to the SIM decrease while timbre remains comparatively well preserved. To assess the role of training data, we examine whether this pattern persists with encoders fine-tuned on the same corpus.
We therefore introduce W-ID, which shares W-TBR's fine-tuning data (VoxCeleb1\&2~\citep{Nagrani17,Chung18b}, 7,323 speakers) and uses a similar WavLM Large architecture. Both encoders are trained for six epochs~\citep{gengembre24_interspeech}. W-ID uses the W-SPK encoder\footnote{\url{https://huggingface.co/Orange/Speaker-wavLM-id}} to capture overall speaker identity, while W-TBR additionally uses a frozen prosody encoder trained on voice-converted speech to extract complementary timbre information.

We evaluate W-ID on the same generated and reference recordings as SIM and W-TBR in Tab.~\ref{tab:downstream-cv3}.
As shown in Tab.~\ref{tab:downstream-speaker-similarity}, W-ID reproduces the trend observed with SIM: all five variants trained with an additional judge obtain lower W-ID scores than the content-only baseline on every subset, while W-TBR generally shows smaller decreases. Thus, the contrast between overall speaker similarity and timbre similarity persists with encoders sharing the same fine-tuning corpus and training duration. This result supports the interpretation in the main text that the decrease in conventional speaker similarity partly reflects prosodic changes, with speaker timbre comparatively better preserved.

\begin{table*}[t]
  \centering
  \footnotesize
  \setlength{\tabcolsep}{3pt}
  \renewcommand{\arraystretch}{1.12}
  \resizebox{\textwidth}{!}{%
  \begin{tabular}{@{}lccc@{\hspace{10pt}}ccc@{\hspace{10pt}}ccc@{}}
    \toprule
    \multirow{2}{*}{\textbf{Reward setting}} & \multicolumn{3}{c}{\textbf{ZH}} & \multicolumn{3}{c}{\textbf{EN}} & \multicolumn{3}{c}{\textbf{ZH-hard}} \\
    \cmidrule(lr){2-4}\cmidrule(lr){5-7}\cmidrule(lr){8-10}
    & \textbf{SIM} & \textbf{W-TBR} & \textbf{W-ID}
    & \textbf{SIM} & \textbf{W-TBR} & \textbf{W-ID}
    & \textbf{SIM} & \textbf{W-TBR} & \textbf{W-ID} \\
    \midrule
    Base (Step 0) & 77.75 & 89.41 & 84.18 & 69.77 & 82.35 & 74.71 & 76.10 & 88.74 & 81.92 \\
    Content only & 77.44 \textcolor{red!70!black}{($-0.32$)} & 89.40 \textcolor{red!70!black}{($-0.01$)} & 83.92 \textcolor{red!70!black}{($-0.26$)} & 68.94 \textcolor{red!70!black}{($-0.83$)} & 82.35 \textcolor{blue!70!black}{($+0.01$)} & 73.90 \textcolor{red!70!black}{($-0.81$)} & 75.50 \textcolor{red!70!black}{($-0.60$)} & 88.47 \textcolor{red!70!black}{($-0.27$)} & 81.41 \textcolor{red!70!black}{($-0.51$)} \\
    \midrule
    Content + SpeechJudge-BTRM & 77.10 \textcolor{red!70!black}{($-0.65$)} & 89.29 \textcolor{red!70!black}{($-0.13$)} & 83.68 \textcolor{red!70!black}{($-0.51$)} & 68.58 \textcolor{red!70!black}{($-1.19$)} & 82.32 \textcolor{red!70!black}{($-0.03$)} & 73.68 \textcolor{red!70!black}{($-1.04$)} & 75.08 \textcolor{red!70!black}{($-1.02$)} & 88.28 \textcolor{red!70!black}{($-0.46$)} & 81.19 \textcolor{red!70!black}{($-0.73$)} \\
    Content + Audiobox CE & 76.84 \textcolor{red!70!black}{($-0.92$)} & 89.18 \textcolor{red!70!black}{($-0.23$)} & 83.48 \textcolor{red!70!black}{($-0.70$)} & 67.62 \textcolor{red!70!black}{($-2.15$)} & 82.20 \textcolor{red!70!black}{($-0.15$)} & 72.62 \textcolor{red!70!black}{($-2.09$)} & 74.06 \textcolor{red!70!black}{($-2.04$)} & 87.89 \textcolor{red!70!black}{($-0.85$)} & 80.27 \textcolor{red!70!black}{($-1.65$)} \\
    Content + Audiobox CU & 76.79 \textcolor{red!70!black}{($-0.96$)} & 89.18 \textcolor{red!70!black}{($-0.23$)} & 83.46 \textcolor{red!70!black}{($-0.73$)} & 66.38 \textcolor{red!70!black}{($-3.40$)} & 80.71 \textcolor{red!70!black}{($-1.64$)} & 71.02 \textcolor{red!70!black}{($-3.69$)} & 73.85 \textcolor{red!70!black}{($-2.25$)} & 87.59 \textcolor{red!70!black}{($-1.15$)} & 80.52 \textcolor{red!70!black}{($-1.40$)} \\
    Content + DeEAR Expressive Scorer & 77.23 \textcolor{red!70!black}{($-0.52$)} & 89.12 \textcolor{red!70!black}{($-0.30$)} & 83.64 \textcolor{red!70!black}{($-0.55$)} & 68.08 \textcolor{red!70!black}{($-1.69$)} & 82.02 \textcolor{red!70!black}{($-0.32$)} & 73.22 \textcolor{red!70!black}{($-1.50$)} & 75.10 \textcolor{red!70!black}{($-1.00$)} & 88.02 \textcolor{red!70!black}{($-0.72$)} & 81.36 \textcolor{red!70!black}{($-0.56$)} \\
    \midrule
    \rowcolor{gray!15}
    Content + ExpCritic & 75.93 \textcolor{red!70!black}{($-1.83$)} & 88.81 \textcolor{red!70!black}{($-0.60$)} & 82.92 \textcolor{red!70!black}{($-1.26$)} & 65.46 \textcolor{red!70!black}{($-4.31$)} & 80.78 \textcolor{red!70!black}{($-1.57$)} & 70.21 \textcolor{red!70!black}{($-4.50$)} & 73.07 \textcolor{red!70!black}{($-3.03$)} & 87.68 \textcolor{red!70!black}{($-1.06$)} & 79.98 \textcolor{red!70!black}{($-1.94$)} \\
    \bottomrule
  \end{tabular}%
  }
  \caption{Three similarity metrics for the seven CosyVoice 3 variants on SeedTTS-Eval. SIM uses WavLM Large with ECAPA-TDNN; W-TBR and W-ID use the timbre and speaker-identity encoders of \citet{gengembre24_interspeech}, respectively. Parentheses show changes from Base (Step 0) within each subset, with blue indicating improvements and red indicating declines. Gray marks the ExpCritic reward variant.}
  \label{tab:downstream-speaker-similarity}
\end{table*}

\subsection{Multilingual Evaluation on CV3-Eval}
\label{app:cv3eval-multilingual}

We additionally evaluate the same seven CosyVoice 3 variants on CV3-Eval. The evaluation covers nine languages and two challenging subsets (ZH-hard and EN-hard), totaling 4,624 conditions per model. Each language has 500 conditions; ZH-hard and EN-hard contain 60 and 64, respectively.
We report content accuracy, raw ExpCritic scores, and DNSMOS P.808 in Tab.~\ref{tab:cv3eval-content-expressiveness-quality}, and the three similarity metrics in Tab.~\ref{tab:cv3eval-speaker-similarity}. We use CER for ZH, ZH-hard, Japanese (JA), and Korean (KO), and WER for the other subsets, with Paraformer-zh for Chinese automatic speech recognition and Whisper-large-v3 for the remaining languages. Unlike SIM on SeedTTS-Eval, SIM here uses ERes2Net~\citep{chen23o_interspeech}; W-TBR and W-ID use the encoders described above.

Overall, Tabs.~\ref{tab:cv3eval-content-expressiveness-quality} and~\ref{tab:cv3eval-speaker-similarity} show that Content + ExpCritic achieves the highest ExpCritic scores on all 11 subsets. Relative to the base model, it reduces CER/WER on nine of the 11 subsets, while timbre similarity (W-TBR) and DNSMOS P.808 scores remain broadly comparable. Although RL training uses only Chinese and English, the gains extend to the other seven languages, suggesting cross-lingual generalization. These results support ExpCritic's effectiveness as an RL reward for improving speech expressiveness across languages.

\begin{table*}[t]
  \centering
  \footnotesize
  \setlength{\tabcolsep}{2pt}
  \renewcommand{\arraystretch}{1.12}
  \begin{tabular*}{\textwidth}{@{\extracolsep{\fill}}ll*{11}{c}@{}}
    \toprule
    \textbf{Metric} & \textbf{Reward setting} & \textbf{ZH} & \textbf{EN} & \textbf{ZH-hard} & \textbf{EN-hard} & \textbf{JA} & \textbf{KO} & \textbf{DE} & \textbf{ES} & \textbf{FR} & \textbf{IT} & \textbf{RU} \\
    \midrule
    \multirow{7}{*}{CER/WER$\,\downarrow$} & Base (Step 0) & 3.81 & 5.34 & 9.35 & 8.64 & 7.15 & 5.66 & 6.64 & 3.97 & 12.01 & 6.59 & 6.97 \\
     & Content only & \uline{3.57} & \textbf{4.33} & \textbf{7.48} & 7.71 & \uline{6.04} & \uuline{5.16} & \uline{6.14} & \textbf{3.43} & 10.83 & \textbf{5.09} & \uline{6.06} \\
     & Content + BTRM & \uuline{3.53} & 5.20 & \uuline{7.57} & 8.05 & \textbf{5.66} & 5.34 & \uuline{6.13} & \uline{3.97} & \uline{10.73} & \uuline{5.39} & \textbf{6.04} \\
     & Content + CE & \textbf{3.48} & 4.79 & \uline{7.81} & \uline{6.52} & \uuline{5.93} & \textbf{4.95} & 6.30 & 4.12 & \textbf{9.99} & \uline{5.63} & \uuline{6.05} \\
     & Content + CU & 3.72 & \uuline{4.46} & 8.40 & \uuline{6.48} & 6.47 & \uline{5.24} & 6.96 & \uuline{3.78} & \uuline{10.63} & 5.86 & 6.43 \\
     & Content + DeEAR & 3.75 & 5.10 & 8.89 & 7.91 & 6.94 & 6.77 & 6.89 & 4.06 & 11.82 & 5.84 & 7.05 \\
    \rowcolor{gray!15}
     & Content + ExpCritic & 3.67 & \uline{4.68} & 8.01 & \textbf{6.17} & 6.34 & 5.57 & \textbf{5.93} & 4.01 & 11.83 & 6.17 & 7.84 \\
    \midrule
    \multirow{7}{*}{Exp$\,\uparrow$} & Base (Step 0) & 0.58 & 2.55 & -0.01 & 0.66 & 2.63 & 3.54 & 2.64 & 2.36 & 1.73 & 2.12 & 2.24 \\
     & Content only & 1.50 & 3.51 & 0.93 & 2.45 & 3.04 & 3.75 & 3.06 & 2.80 & 2.23 & 2.67 & 2.69 \\
     & Content + BTRM & \uline{2.00} & \uline{3.87} & 1.34 & 2.65 & 3.05 & 3.79 & \uuline{3.16} & \uuline{2.95} & 2.25 & \uline{2.81} & \uline{2.70} \\
     & Content + CE & \uuline{2.01} & \uuline{4.10} & \uuline{2.12} & \uuline{3.26} & \uuline{3.19} & \uline{3.87} & 3.10 & \uline{2.95} & \uuline{2.30} & \uuline{2.89} & \uuline{2.83} \\
     & Content + CU & 1.87 & 3.86 & \uline{1.53} & \uline{2.99} & \uline{3.07} & \uuline{3.87} & \uline{3.11} & 2.87 & \uline{2.30} & 2.81 & 2.63 \\
     & Content + DeEAR & 1.15 & 2.87 & 0.45 & 1.32 & 2.89 & 3.64 & 2.72 & 2.53 & 1.97 & 2.33 & 2.44 \\
    \rowcolor{gray!15}
     & Content + ExpCritic & \textbf{2.41} & \textbf{4.26} & \textbf{2.75} & \textbf{4.05} & \textbf{3.29} & \textbf{3.94} & \textbf{3.28} & \textbf{3.04} & \textbf{2.45} & \textbf{2.95} & \textbf{2.87} \\
    \midrule
    \multirow{7}{*}{P.808$\,\uparrow$} & Base (Step 0) & \textbf{3.87} & \textbf{3.84} & 3.79 & 3.97 & \uline{3.80} & \uuline{3.86} & \textbf{3.80} & \textbf{3.83} & \textbf{3.79} & \uuline{3.76} & \textbf{3.83} \\
     & Content only & \uuline{3.85} & \uuline{3.83} & 3.80 & \textbf{3.99} & 3.80 & \textbf{3.87} & \uuline{3.78} & \uline{3.81} & \uuline{3.77} & \textbf{3.76} & \uuline{3.82} \\
     & Content + BTRM & 3.83 & \uline{3.81} & \textbf{3.83} & \uuline{3.98} & \textbf{3.81} & 3.84 & \uline{3.77} & 3.80 & \uline{3.75} & 3.75 & 3.81 \\
     & Content + CE & 3.84 & 3.81 & 3.79 & \uline{3.98} & \uuline{3.80} & \uline{3.85} & 3.77 & \uuline{3.81} & 3.75 & 3.75 & \uline{3.81} \\
     & Content + CU & \uline{3.85} & 3.80 & \uuline{3.81} & 3.95 & 3.79 & 3.85 & 3.76 & 3.80 & 3.75 & \uline{3.75} & 3.79 \\
     & Content + DeEAR & 3.84 & 3.80 & \uline{3.81} & 3.93 & 3.77 & 3.83 & 3.76 & 3.78 & 3.73 & 3.74 & 3.80 \\
    \rowcolor{gray!15}
     & Content + ExpCritic & 3.82 & 3.80 & 3.75 & 3.94 & 3.77 & 3.82 & 3.76 & 3.79 & 3.73 & 3.74 & 3.79 \\
    \bottomrule
  \end{tabular*}
    \caption{Performance of CosyVoice 3 RL variants on CV3-Eval across content accuracy (CER/WER), mean raw ExpCritic score (Exp), and speech quality (DNSMOS P.808). BTRM, CE, CU, and DeEAR denote SpeechJudge-BTRM, Audiobox CE, Audiobox CU, and DeEAR Expressive Scorer rewards, respectively. \textbf{Bold}, \protect\uuline{double underline}, and \protect\uline{single underline} mark the top three results per subset and metric; gray shading highlights Content + ExpCritic.}

  \label{tab:cv3eval-content-expressiveness-quality}
\end{table*}

\begin{table*}[t]
  \centering
  \footnotesize
  \setlength{\tabcolsep}{2pt}
  \renewcommand{\arraystretch}{1.12}
  \begin{tabular*}{\textwidth}{@{\extracolsep{\fill}}ll*{11}{c}@{}}
    \toprule
    \textbf{Metric} & \textbf{Reward setting} & \textbf{ZH} & \textbf{EN} & \textbf{ZH-hard} & \textbf{EN-hard} & \textbf{JA} & \textbf{KO} & \textbf{DE} & \textbf{ES} & \textbf{FR} & \textbf{IT} & \textbf{RU} \\
    \midrule
    \multirow{7}{*}{SIM$\,\uparrow$} & Base (Step 0) & \textbf{79.91} & \textbf{74.17} & \textbf{78.28} & \textbf{74.85} & \textbf{77.44} & \textbf{79.67} & \textbf{78.09} & \textbf{79.04} & \textbf{76.68} & \textbf{76.71} & \textbf{77.09} \\
     & Content only & \uuline{79.37} & \uuline{73.19} & \uuline{77.38} & \uline{73.47} & \uuline{77.19} & \uline{79.34} & \uuline{77.39} & \uuline{78.70} & \uuline{75.84} & \uline{76.28} & \uline{76.47} \\
     & Content + BTRM & 78.95 & \uline{73.05} & \uline{76.72} & \uuline{73.48} & \uline{77.09} & 79.05 & \uline{77.08} & 78.46 & 75.47 & \uuline{76.38} & \uuline{76.58} \\
     & Content + CE & \uline{79.03} & 72.59 & 76.23 & 71.86 & 77.06 & \uuline{79.39} & 77.08 & \uline{78.55} & \uline{75.47} & 76.14 & 76.42 \\
     & Content + CU & 78.67 & 71.31 & 75.48 & 70.64 & 76.37 & 78.94 & 76.22 & 77.66 & 74.34 & 75.47 & 75.39 \\
     & Content + DeEAR & 79.01 & 72.40 & 76.61 & 72.12 & 76.41 & 78.26 & 76.65 & 78.40 & 75.20 & 76.03 & 76.03 \\
    \rowcolor{gray!15}
     & Content + ExpCritic & 78.49 & 70.88 & 75.54 & 69.48 & 76.36 & 78.69 & 76.48 & 77.85 & 74.30 & 75.01 & 75.12 \\
    \midrule
    \multirow{7}{*}{W-TBR$\,\uparrow$} & Base (Step 0) & \textbf{86.43} & \textbf{79.71} & \uuline{85.45} & \uuline{79.43} & \textbf{85.69} & \uuline{86.25} & \textbf{82.60} & \textbf{84.05} & \textbf{81.02} & 81.93 & \textbf{84.19} \\
     & Content only & 86.06 & \uline{79.21} & \textbf{85.68} & \uline{79.13} & \uline{85.51} & 85.98 & \uline{82.43} & \uuline{83.87} & \uuline{80.54} & 81.91 & \uline{83.89} \\
     & Content + BTRM & \uuline{86.18} & \uuline{79.38} & \uline{85.12} & \textbf{79.93} & \uuline{85.51} & \uline{86.18} & \uuline{82.47} & \uline{83.71} & 80.09 & \uline{82.11} & 83.70 \\
     & Content + CE & \uline{86.16} & 78.81 & 83.52 & 78.20 & 85.38 & \textbf{86.27} & 81.97 & 83.35 & 80.24 & \uuline{82.19} & \uuline{84.05} \\
     & Content + CU & 85.79 & 78.16 & 84.33 & 78.19 & 85.15 & 85.74 & 81.12 & 82.69 & 79.82 & 81.25 & 83.18 \\
     & Content + DeEAR & 85.91 & 79.02 & 85.06 & 78.99 & 85.05 & 84.98 & 82.01 & 83.56 & \uline{80.34} & \textbf{82.28} & 83.61 \\
    \rowcolor{gray!15}
     & Content + ExpCritic & 85.55 & 78.04 & 84.70 & 78.11 & 85.14 & 85.46 & 81.81 & 82.92 & 79.71 & 81.45 & 82.97 \\
    \midrule
    \multirow{7}{*}{W-ID$\,\uparrow$} & Base (Step 0) & \textbf{81.75} & \textbf{71.46} & \textbf{80.02} & \textbf{71.08} & \textbf{78.20} & \textbf{80.16} & \textbf{76.06} & \textbf{80.13} & \textbf{75.76} & \textbf{75.12} & \textbf{78.82} \\
     & Content only & \uuline{81.32} & \uuline{70.08} & \uuline{79.96} & \uline{69.01} & \uuline{77.83} & \uline{79.60} & \uline{75.22} & \uuline{79.93} & \uuline{74.59} & 74.51 & \uuline{78.49} \\
     & Content + BTRM & 81.09 & \uline{69.53} & 79.01 & \uuline{69.44} & \uline{77.69} & \uuline{79.71} & \uuline{75.28} & \uline{79.93} & 73.91 & \uline{74.67} & 78.22 \\
     & Content + CE & 81.03 & 68.24 & 77.80 & 64.92 & 77.34 & 79.39 & 74.56 & 79.22 & 73.81 & 74.58 & \uline{78.26} \\
     & Content + CU & 80.96 & 67.14 & 78.44 & 65.31 & 76.97 & 79.28 & 73.67 & 78.44 & 73.47 & 73.63 & 77.01 \\
     & Content + DeEAR & \uline{81.27} & 69.30 & \uline{79.71} & 67.48 & 76.98 & 78.63 & 74.88 & 79.43 & \uline{74.28} & \uuline{74.91} & 78.17 \\
    \rowcolor{gray!15}
     & Content + ExpCritic & 80.40 & 66.54 & 77.35 & 63.40 & 76.95 & 78.98 & 74.28 & 78.68 & 73.27 & 73.52 & 76.85 \\
    \bottomrule
  \end{tabular*}
\caption{Speaker similarity evaluation of CosyVoice 3 RL variants on CV3-Eval across three metrics, where SIM uses ERes2Net, W-TBR and W-ID follow App.~\ref{app:speaker-similarity-comparison}, and reward labels follow Tab.~\ref{tab:cv3eval-content-expressiveness-quality}. \textbf{Bold}, \protect\uuline{double underline}, and \protect\uline{single underline} mark the top three results per subset and metric; gray shading highlights Content + ExpCritic.}

  \label{tab:cv3eval-speaker-similarity}
\end{table*}

\subsection{A/B Preference Test of Speech Expressiveness}
\label{app:downstream-ab-test}

\par\noindent\textbf{Comparison setup.} We evaluate whether the expressiveness gains from using ExpCritic as an RL reward are reflected in listener preferences. We compare Content + ExpCritic against six alternatives: the base CosyVoice 3 model, Content only, Content + SpeechJudge-BTRM, Content + Audiobox CE, Content + Audiobox CU, and Content + DeEAR Expressive Scorer. We sample 480 conditions from SeedTTS-Eval: 200 from ZH, 200 from EN, and 80 from ZH-hard. For each condition, the pair contains one recording from Content + ExpCritic and one from the comparator.

\par\noindent\textbf{Listeners and blind evaluation.} All six comparisons use the same 480 test conditions, yielding 2,880 speech pairs in total. We recruit 16 bilingual listeners fluent in both Chinese and English, and each evaluates 30 pairs per comparison (180 pairs per listener), all drawn from distinct conditions so no listener hears the same text twice. To prevent bias, all clips are anonymized without system labels, clip order is randomized within each pair, and the trial sequence is shuffled for each listener. Each pair is judged once following App.~\ref{app:human-evaluation-guidelines}, producing 480 judgments per comparison across all 16 listeners.

\end{document}